\documentclass{aastex702}

\usepackage{amsmath}
\usepackage{xcolor}
\DeclareRobustCommand{\revisionred}[1]{\textcolor{black}{#1}}
\usepackage{booktabs}
\usepackage{xurl}
\usepackage{placeins}
\usepackage{capt-of}


\renewcommand{\dbltopfraction}{0.92}
\renewcommand{\dblfloatpagefraction}{0.86}
\newcommand{\code}[1]{\texttt{\detokenize{#1}}}
\newcommand{\fsrq}{f_{\rm F}}
\newcommand{\pfsrq}{p_{\rm FSRQ}}
\newcommand{\fbar}{\overline{f}_{\rm F}}

\journalinfo{Draft version \today\hfill\normalfont Accepted for publication in ApJS}
\shorttitle{FL16Y BCU Candidate Classification}
\shortauthors{Ye et al.}

\begin{document}
\raggedbottom
\enlargethispage{-15pt}

\title{A Machine-Learning View of Gamma-Ray Blazars: BCU Classification and the Blazar Sequence}

	\newcommand{\cwnuphys}{
		School of Physics and Astronomy,
		China West Normal University,
		Nanchong 637009, Sichuan,
		People's Republic of China}
	
	\newcommand{\ynuastro}{
		Department of Astronomy,
		School of Physics and Astronomy,
		Key Laboratory of Astroparticle Physics of Yunnan Province,
		Yunnan University,
		Kunming 650091, Yunnan,
		People's Republic of China}
	
	\newcommand{\ynufeai}{
		School of Information and Artificial Intelligence
		(Institute of Intelligence Applications) \&
		Yunnan Key Laboratory of Service Computing,
		Yunnan University of Finance and Economics,
		Kunming 650221, Yunnan,
		People's Republic of China}
	
	\newcommand{\cnu}{
		Chengdu Neusoft University,
		Chengdu 611844, Sichuan,
		People's Republic of China}

	\author[
	orcid=0009-0000-3596-5185,
	gname={Yingzhi},
	sname={Ye}
	]{Yingzhi Ye}
	\affiliation{\cwnuphys}
	\email{2471502217@qq.com}

	\author[
	orcid=0000-0002-3132-1507,
	gname={Ke-Rui},
	sname={Zhu}
	]{Ke-Rui Zhu}
	\affiliation{\ynuastro}
	\email{zhukerui0810@163.com}

	\author[
	orcid=0000-0001-7985-4129,
	gname={Yunchuan},
	sname={Xiang}
	]{Yunchuan Xiang}
	\affiliation{\cwnuphys}
	\email{xiangyunchuan@cwnu.edu.cn}

	\author[
	gname={Xiankai},
	sname={Pang}
	]{Xiankai Pang}
	\affiliation{\cwnuphys}
	\email{xkpang@cwnu.edu.cn}

	\author[
	gname={Qingquan},
	sname={Jiang}
	]{Qingquan Jiang}
	\affiliation{\cwnuphys}
	\email{qqjiangphys@yeah.net}

	\author[
	gname={Yangping},
	sname={Luo}
	]{Yangping Luo}
	\affiliation{\cwnuphys}
	\email{luoyangping789@163.com}

\author[
gname={Hao},
sname={Chen}
]{Hao Chen}
\affiliation{\cnu}
\email{wchrter@gmail.com}

\author[
gname={Hui},
sname={Li}
]{Hui Li}
\affiliation{\cwnuphys}
\email{2777512503@qq.com}

	\author[
	gname={Kun},
	sname={Wang}
	]{Kun Wang}
	\affiliation{\ynufeai}
	\email{yunnanwk@126.com}

	\correspondingauthor{Ke-Rui Zhu, Yunchuan Xiang}

	\makeatletter
	\gdef\@@email{%
		zhukerui0810@163.com, %
		xiangyunchuan@cwnu.edu.cn%
	}
	\makeatother

\begin{abstract}
In the Fermi-LAT FL16Y source list, 36.26\% of cataloged blazars and blazar candidates lack secure optical subclassifications before the analysis cuts. We use machine learning to classify high-Galactic-latitude blazar candidates of uncertain type (BCUs) and examine the BL Lac--FSRQ population ordering. A Tabular Prior-Data Fitted Network (TabPFN-3) classifier using eight features selected from 30 gamma-ray observables achieves a post-selection five-fold balanced accuracy of $0.9125 \pm 0.0157$ (mean $\pm$ standard deviation). Applying the classifier to 1236 BCUs yields 702 FSRQ-like and 534 BL Lac-like candidates. In the unsupervised analysis, principal component analysis (PCA), uniform manifold approximation and projection (UMAP), and t-distributed stochastic neighbor embedding (t-SNE) give different views of the 30-feature space. \revisionred{The representations show regions with different subclass compositions and a consistent local ordering.} We quantify local composition using the mean FSRQ-neighbor fraction, $\overline{f}_{\rm F}$. \revisionred{The 15 spectroscopically confirmed changing-look blazars (CLBs) span a broad range of FSRQ scores, with a median of 0.795 indicating an FSRQ-like tendency in their gamma-ray features.} Toward the FSRQ-dominated side, synchrotron peak frequency decreases and Compton dominance increases, consistent with population-level trends in the blazar-sequence framework. For BCUs, \revisionred{the TabPFN FSRQ score} $p_{\rm FSRQ}$ correlates strongly with $\overline{f}_{\rm F}$ (Spearman $\rho=0.9407$). The catalog reports both diagnostics for spectroscopic follow-up and population studies.
\end{abstract}

\keywords{
\uat{Astrostatistics}{1882} ---
\uat{BL Lacertae objects}{158} ---
\uat{Catalogs}{205} ---
\uat{Classification}{1907} ---
\uat{Flat-spectrum radio quasars}{2163} ---
\uat{Spectral energy distribution}{2129}
}

\section{Introduction}
\label{sec:intro}

Blazars are a subclass of active galactic nuclei (AGNs) whose relativistic jets are oriented close to the line of sight. Based on their optical spectra, they are conventionally divided into flat-spectrum radio quasars (FSRQs), which exhibit prominent broad emission lines, and BL Lacertae objects (BL Lacs), whose emission lines are weak or absent. A rest-frame equivalent-width threshold of approximately $5\,\text{\AA}$ is commonly used to distinguish the two subclasses \citep{UrryPadovani1995,Abdo2010SED}. Blazars and blazar candidates account for a large fraction of the gamma-ray sources detected by the \textit{Fermi} Large Area Telescope (Fermi-LAT) \citep{Ajello2020_4LAC,Ballet2026FL16Y}. However, some blazar-like sources cannot be securely classified as BL Lacs or FSRQs because their optical spectra are unavailable, \revisionred{are of insufficient quality}, or are strongly diluted by the nonthermal jet continuum. These sources are designated blazar candidates of uncertain type (BCUs) \citep{Ackermann2015_3LAC,Ajello2022_4LACDR3}.

BL Lacs and FSRQs differ in several gamma-ray observables, including spectral indices, spectral curvature, and variability \citep{Ackermann2011_2LAC,Ackermann2015_3LAC,Ajello2020_4LAC}. Earlier studies used these differences in supervised machine-learning models to assign candidate subclasses to BCUs \citep[e.g.,][]{Chiaro2016BFlaP,Lefaucheur2017AandA,Kang2019ApJ,Kovacevic2020BCU,Butter2022BNN,Sahakyan2023BCU,Tolamatti2023BCU,Cooper2023AGN,Agarwal2023BCU,Bhatta2024BlazarML,Oukacha2025Evolution}. Related methods have also been used to identify AGN and pulsar candidates among unassociated \textit{Fermi} sources \citep{SazParkinson2016ML,Zhu2021AGNPSR}. Several studies have also suggested that a simple binary division may not fully describe the blazar population. Instead, blazars may form a continuous population sequence extending from FSRQs through low-, intermediate-, and high-synchrotron-peaked BL Lacs. This proposed ordering is commonly called the blazar sequence \citep{Fossati1998BlazarSequence,Ghisellini1998BlazarSequence,Ghisellini2017FermiSequence}. In the classical framework, increasing radiative power is generally associated with lower synchrotron and inverse-Compton peak frequencies and greater Compton dominance \citep{Fossati1998BlazarSequence,Ghisellini1998BlazarSequence,Ghisellini2017FermiSequence,KerbyFalcone2023BlazarSequence,WanXue2024BlazarSequence}. Nevertheless, the existence, universality, and physical interpretation of this sequence remain open questions.

Using unsupervised machine learning on multiwavelength data, \citet{Kudryavtsev2024Cluster} found that Roma-BZCAT blazars exhibit a largely continuous distribution in feature space, with no clearly localized groups. More recently, \citet{Oukacha2025Evolution} used a supervised classifier to derive latent representations from 4LAC-DR3 observables and recovered a continuous population structure connecting FSRQs and BL Lacs. Because the latent features in \citet{Oukacha2025Evolution} were derived from a classifier optimized to discriminate FSRQs from BL Lacs, their geometry may partly reflect class-specific information. This leaves open how the gamma-ray feature space organizes the two subclasses when the representations are constructed without class labels.

We use machine learning to investigate statistical BCU classification and the BL Lac--FSRQ population ordering in the public 16-year Fermi-LAT source list (FL16Y). In the supervised branch, we use the Tabular Prior-Data Fitted Network, version 3 (TabPFN-3) \citep{Hollmann2025TabPFN,Grinsztajn2026TabPFN3}, to classify BCUs as FSRQ-like or BL Lac-like candidates. In parallel, we apply multiple unsupervised dimensionality-reduction techniques to characterize the distributions of BL Lacs, FSRQs, and BCUs in gamma-ray feature space and quantify their local population composition. \revisionred{We examine the score and local-composition distributions of changing-look blazars (CLBs) with multi-epoch optical spectroscopic evidence and of candidates for spectroscopic follow-up.} We examine how synchrotron peak frequency and Compton dominance vary along the ordering to assess consistency with the blazar-sequence framework.

The paper is organized as follows. Section~\ref{sec:data} describes the FL16Y sample, gamma-ray features, and external spectral energy distribution (SED) and changing-look blazar samples. Section~\ref{sec:supervised} presents the supervised classification of BCUs, including feature selection and model evaluation. Section~\ref{sec:unsupervised} describes the unsupervised representation-learning analysis and quantitative characterization of the BL Lac--FSRQ population ordering. Section~\ref{sec:results} compares the supervised and unsupervised results and examines changing-look blazars, gamma-ray and SED trends along the ordering, and implications for spectroscopic follow-up. Section~\ref{sec:summary} summarizes the main conclusions. The appendices provide supplementary methodological details and descriptions of the machine-readable data products.

\enlargethispage{-4pt}

\section{Data and Feature Construction}
\label{sec:data}

\subsection{FL16Y Sample}
\label{subsec:fl16y}

We use FL16Y (\textit{Fermi}-LAT 16-year Source List) \citep{FSSC_FL16Y,Ballet2026FL16Y,Abdollahi2022_4FGLDR3} from the \textit{Fermi} Science Support Center\footnote{\url{https://fermi.gsfc.nasa.gov/ssc/data/access/lat/fl16y/}}. All analyses use the FITS file \code{gll_psc_v41.fit} from the frozen FL16Y revision 2 release of 2026 April 28. FL16Y is an intermediate product preceding the anticipated 5FGL catalog, and later updates may change individual quantities \citep{FSSC_FL16Y}. The list contains 7220 sources and covers LAT observations from 2008 August 4 to 2024 August 2 over 50 MeV--1 TeV \citep{FSSC_FL16Y,Ballet2026FL16Y}. We use its classification, spectral, variability, flux, association, and quality fields.

We select FSRQs, BL Lacs, and BCUs from \code{CLASS1} after trimming whitespace and converting class strings to lowercase. Merging identified  and associated  classes gives 835 FSRQs, 1825 BL Lacs, and 1513 BCUs (4173 sources) \citep{Ballet2026FL16Y}. BL Lacs and FSRQs then define the supervised labels, and BCUs constitute the prediction target. We exclude all other gamma-ray classes.

We restrict FSRQs, BL Lacs, and BCUs to $|b|=|{\rm GLAT}|>10^\circ$ to limit the effects of Galactic diffuse emission and source confusion near the plane \citep{Abdollahi2020_4FGL,Ajello2020_4LAC}. For the labeled sample, we require \code{Flags = 0} and exclude \code{SpectrumType = PLSuperExpCutoff}. The spectral-model cut removes a form absent among the high-latitude BCUs.

We retain BCUs with \code{CLASS1 = bcu} and $|b|>10^\circ$. Of the 1236 BCUs, 1034 have \code{Flags = 0} and 202 have nonzero \code{Flags}. BCUs are held out of supervised feature selection, fitting, cross-validation, and evaluation. We report the mean and dispersion of their predictions across the five fitted models. The scores for BCUs with nonzero \code{Flags} warrant particular scrutiny because training uses only sources with \code{Flags = 0}.

The resulting sample contains 1591 BL Lacs, 707 FSRQs, and 1236 BCUs (3534 sources). The 2298 labeled sources form the supervised sample. A labeled source has an FL16Y BL Lac or FSRQ subclass assignment, with spectroscopic evidence and data quality that may differ among sources. All 3534 sources enter the unsupervised preprocessing and coordinate fits. BCUs therefore contribute to the geometry, and catalog labels enter afterward for display and for composition measurements among labeled neighbors. The resulting maps describe the analyzed sample. We choose the representation settings solely by neighborhood preservation relative to the standardized 30-dimensional feature space.

\subsection{Gamma-ray Features}
\label{subsec:features}

The 30 continuous gamma-ray features describe long-term spectral shape, intensity, variability, eight band-resolved energy fluxes, seven adjacent-band hardness ratios, and flux histories. The fields \code{Source_Name}, \code{CLASS}, and \code{SpectrumType} are metadata. We use \code{CLASS} to define the supervised labels and to interpret the fitted representations. We use natural logarithms to construct derived features from positive source-level quantities spanning several orders of magnitude and transform fractional variability as \revisionred{$\ln(1+F_{\rm var})$}. Following earlier gamma-ray feature studies \citep{SazParkinson2016ML,Zhu2026Redshift}, we calculate the adjacent-band hardness ratio as \revisionred{${\rm HR}_{i,i+1}=(F_{i+1}-F_i)/(F_{i+1}+F_i)$}. We summarize the mid-energy flux as $F_4+F_5+F_6$ and the hard-to-soft contrast as $(F_7+F_8)/(F_1+F_2+F_3)$. Undefined logarithms and ratios are retained as missing values and handled separately in each analysis branch. Appendix Table~\ref{tab:feature_definitions} gives the fields, units, and selection status. Appendix~\ref{app:features} gives the definitions.

The supervised analysis starts from these 30 candidate features. We pass them to TabPFN without additional standardization, normalization, one-hot encoding, sample weighting, or manual imputation. TabPFN applies its own preprocessing \citep{PriorLabsTabPFNImproving}. Among labeled sources, \code{LP_beta} is the only one of the 30 features with catalog-provided missing values. We retain missing \code{LP_beta} values as \code{NaN} for TabPFN; input validation rejects infinite values and non-numeric strings. Band-flux columns retain their catalog values during recursive feature elimination, including the zeros in \code{nuFnu_Band_8}.

For unsupervised representation learning, we assemble the same 30 continuous features for the combined sample of 3534 sources. This step does not use BL Lac/FSRQ labels, BCU TabPFN FSRQ scores, supervised feature-attribution values, external SED information, or any representation derived from TabPFN. The eight missing \code{LP_beta} values are imputed with the median of the combined sample, 0.0878. To enable the logarithmic transformation, we replace the 25 zero values in \code{nuFnu_Band_8} with the smallest positive value in that band, $7.81\times10^{-28}\ {\rm erg\,cm^{-2}\,s^{-1}}$. This deterministic floor is used only for preprocessing and is not interpreted as a physical flux measurement for these sources. We then apply a $\log_{10}$ transformation to the eight \code{nuFnu_Band} flux columns and standardize all 30 features to zero mean and unit variance. All three representation methods use the same standardized 30-dimensional feature matrix, without additional weighting of individual features or feature groups.

\subsection{External SED Quantities and Literature Samples}
\label{subsec:external}

For the broadband comparison, we cross-match the fixed FL16Y sample with the 4LAC-DR3 value-added table, which is based on 4FGL-DR3 \citep{FSSC_4LACDR3,Ajello2022_4LACDR3,Abdollahi2022_4FGLDR3}. We first match exact source names through the FL16Y \code{ASSOC_FGL} field. If that fails, we accept \code{ASSOC1} only when it identifies a unique 4LAC-DR3 counterpart. Matches depend on catalog identifiers alone, without subclass or angular-distance matching. This procedure finds 2130 counterparts among the 2298 labeled sources and 869 among the 1236 BCUs. We use redshift $z$, the observer-frame synchrotron peak frequency $\log_{10}(\nu_{\rm syn}/{\rm Hz})$, and Compton dominance,
\begin{equation}
{\rm CD} =
\frac{(\nu F_\nu)_{\rm HE}}
     {(\nu F_\nu)_{\rm syn}},
\label{eq:compton_dominance}
\end{equation}
where both peak fluxes are expressed in the same energy-flux unit. The catalog estimates the high-energy peak from LAT spectra. We report Compton dominance as $\log_{10}{\rm CD}$. The valid measurements cover 1473 labeled sources and 100 BCUs in redshift, 1779 and 563 in synchrotron peak frequency, and 1553 and 463 in Compton dominance. Each comparison uses the available valid measurements without imputation. We exclude missing or non-finite values and require positive physical quantities before taking logarithms. These quantities are used after supervised feature selection, model fitting, and representation construction and selection.\revisionred{\footnote{\url{https://fermi.gsfc.nasa.gov/ssc/data/access/lat/4LACDR3/}}}

\revisionred{\hypersetup{citecolor=black}%
Multi-epoch optical spectra have documented changes between BL Lac and FSRQ classifications in individual blazars \citep{PenaHerazo2021,AlvarezCrespo2025}. For the spectroscopically documented CLB sample, we require optical spectra from at least two distinct epochs that support a change in classification between BL Lac and FSRQ, together with an unambiguous match to a catalog-labeled BL Lac or FSRQ in our FL16Y analysis sample. Fifteen CLBs meet these criteria: 7 are catalog-labeled BL Lacs and 8 are catalog-labeled FSRQs. The sample includes five sources from \citet{Ruan2014TransitionBlazars}, one (FL16Y J1402.7$+$1601) from \citet{PenaHerazo2021}, six from \citet{Shaw2012}, and three from individual monitoring studies \citep{Mishra2021,He2026,Zhang2025}. The six sources from \citet{Shaw2012} met the BL Lac criteria in continuum-dominated states. In states with weaker optical continua, their broad-line equivalent widths exceeded the observed-frame threshold of 5~\AA{} adopted in that study, satisfying its FSRQ criterion at those epochs. Table~\ref{tab:formal_clb_sample} lists all 15 sources and identifies their spectroscopic references.}

\begin{deluxetable*}{llll}
\tablecaption{\revisionred{Spectroscopically Documented CLBs}\label{tab:formal_clb_sample}}
\tabletypesize{\small}
\tablewidth{0pt}
\tablehead{\colhead{FL16Y source} & \colhead{Optical counterpart}
 & \colhead{FL16Y class} & \colhead{Spectroscopic evidence}}
\startdata
\revisionred{FL16Y J0834.0$+$4224} & \revisionred{SDSS J083353.88$+$422401.8} & \revisionred{FSRQ} & \revisionred{\citet{Ruan2014TransitionBlazars}} \\
\revisionred{FL16Y J1016.0$+$0512} & \revisionred{SDSS J101603.13$+$051302.3} & \revisionred{FSRQ} & \revisionred{\citet{Ruan2014TransitionBlazars}} \\
\revisionred{FL16Y J1250.6$+$0217} & \revisionred{SDSS J125032.57$+$021632.1} & \revisionred{BL Lac} & \revisionred{\citet{Ruan2014TransitionBlazars}} \\
\revisionred{FL16Y J1308.4$+$3546} & \revisionred{SDSS J130823.70$+$354637.0} & \revisionred{FSRQ} & \revisionred{\citet{Ruan2014TransitionBlazars}} \\
\revisionred{FL16Y J2206.8$-$0032} & \revisionred{SDSS J220643.28$-$003102.5} & \revisionred{BL Lac} & \revisionred{\citet{Ruan2014TransitionBlazars}} \\
\revisionred{FL16Y J1402.7$+$1601} & \revisionred{SDSS J140244.51$+$155956.6} & \revisionred{BL Lac} & \revisionred{\citet{PenaHerazo2021}} \\
\revisionred{FL16Y J0058.4$+$3314} & \revisionred{MG3 J005830$+$3311} & \revisionred{FSRQ} & \revisionred{\citet{Shaw2012}} \\
\revisionred{FL16Y J0923.6$+$4124} & \revisionred{B3 0920$+$416} & \revisionred{FSRQ} & \revisionred{\citet{Shaw2012}} \\
\revisionred{FL16Y J1001.2$+$2911} & \revisionred{GB6 J1001$+$2911} & \revisionred{BL Lac} & \revisionred{\citet{Shaw2012}} \\
\revisionred{FL16Y J1607.1$+$1550} & \revisionred{4C $+$15.54} & \revisionred{BL Lac} & \revisionred{\citet{Shaw2012}} \\
\revisionred{FL16Y J2032.0$+$1219} & \revisionred{PKS 2029$+$121} & \revisionred{BL Lac} & \revisionred{\citet{Shaw2012}} \\
\revisionred{FL16Y J2244.2$+$4057} & \revisionred{TXS 2241$+$406} & \revisionred{FSRQ} & \revisionred{\citet{Shaw2012}} \\
\revisionred{FL16Y J1422.5$+$3223} & \revisionred{OQ 334 (B2 1420$+$32)} & \revisionred{FSRQ} & \revisionred{\citet{Mishra2021}} \\
\revisionred{FL16Y J0238.6$+$1637} & \revisionred{AO 0235$+$164} & \revisionred{BL Lac} & \revisionred{\citet{He2026}} \\
\revisionred{FL16Y J1310.5$+$3220} & \revisionred{OP 313 (B2 1308$+$326)} & \revisionred{FSRQ} & \revisionred{\citet{Zhang2025}} \\
\enddata
\tablecomments{\revisionred{The FL16Y class gives the catalog optical subclass. The references give the optical evidence for changes in classification across epochs.}}
\end{deluxetable*}

\revisionred{%
\hypersetup{citecolor=black}%
Of the 111 sources selected in all four Gaussian-mixture clustering configurations of \citet{Kang2025CLBC}, 44 were previously reported and 67 were newly identified candidates. Of these, 101 match sources in our FL16Y analysis sample. After removing the nine sources already in the formal CLB sample, we retain 92 changing-look blazar candidates (CLBCs) for spectroscopic follow-up (Section~\ref{subsec:clbc_followup}). CLBC membership is used only to identify follow-up targets. The 15 spectroscopically documented CLBs and the 92 follow-up candidates are described separately.%
}

\section{Supervised Classification}
\label{sec:supervised}

\subsection{Model and Feature Selection}
\label{subsec:model}

We use the Tabular Prior-Data Fitted Network, version 3 (TabPFN-3) \citep{Hollmann2025TabPFN,Grinsztajn2026TabPFN3,PriorLabsTabPFN} to assign candidate subclasses to BCUs. We then compare the resulting \revisionred{TabPFN FSRQ scores with the neighborhood ordering} derived from the unsupervised representations. We select features by recursive feature elimination guided by SHapley Additive exPlanations (SHAP-RFE) \citep{LundbergLee2017SHAP,Guyon2002RFE}. On a fixed stratified five-fold development partition of the 2298 labeled sources, we calculate the area under the receiver operating characteristic curve (ROC-AUC) in each held-out fold and average it across the five folds for each feature subset. At each step, we fit a separate model to all 2298 labeled sources and compute permutation SHAP values for all of them. SHAP 0.51.0 draws a background sample of 100 sources from this set by default. We remove the feature with the smallest mean absolute SHAP value. Once the eight-feature subset is fixed, we use a separate stratified five-fold partition to obtain performance metrics, \revisionred{out-of-fold (OOF) TabPFN FSRQ scores}, the ROC threshold, and BCU predictions. Feature selection used the \href{https://huggingface.co/Prior-Labs/tabpfn_3/blob/46c92700f29b39e8a6a0ed10f4202d3166f96e27/tabpfn-v3-classifier-v3_20260417_binary.ckpt}{Prior Labs binary-classification checkpoint} (\code{tabpfn-v3-classifier-v3_20260417_binary.ckpt}). The final five-fold evaluation and BCU predictions used the local checkpoint with the same filename. Both stages used TabPFN-3 with \code{fit_with_cache} and \code{balance_probabilities=true}. The final and development partitions use seeds 20260825 and 42, respectively.

The final subset contains \code{Gamma_eff_1GeV}, \code{ln_Pivot_Energy}, \code{FracVar_log1p}, \code{hr34}, \code{hr45}, \code{hr56}, \code{ln_nufnu_hard_to_soft}, and \code{fluxhist_cv}. Together they describe the gamma-ray slope and spectral-fit reference energy, long-term relative variability, and mid-to-high-energy spectral shape. The development ROC-AUC values are 0.96299, 0.96334, 0.96345, and 0.96222 for 10, 9, 8, and 7 features, respectively, so we retain eight. The final folds evaluate the same labeled sources used to choose the subset. The resulting metrics describe internal performance after selection and may be optimistic relative to nested cross-validation or an external test. We report the fold-specific dispersion.

\subsection{Validation on Labeled Sources}
\label{subsec:validation}

\begin{figure}[!htbp]
\centering
\includegraphics[width=0.66\columnwidth]{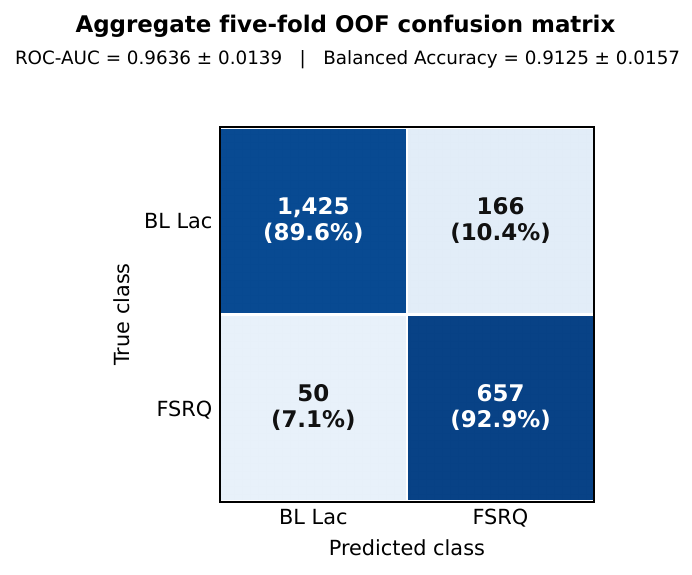}
\figcaption{Aggregate out-of-fold confusion matrix for the final eight-feature TabPFN model on the final five-fold partition of the 2298 labeled sources. Percentages are normalized within the true BL Lac and FSRQ rows. The figure reports the five-fold mean and standard deviation of ROC-AUC and balanced accuracy. Predictions use the aggregate-OOF ROC/Youden threshold $p_{\rm FSRQ}=0.3262$.\label{fig:supervised}}
\end{figure}

Figure~\ref{fig:supervised} shows the aggregate OOF confusion matrix from the final five-fold partition. At the ROC-derived operating threshold, the model recovers 1425/1591 BL Lacs and 657/707 FSRQs. The aggregate accuracy is 0.9060 and the balanced accuracy, the mean of the subclass recalls, is 0.9125. Across folds, the post-selection means and standard deviations are ROC-AUC $=0.9636\pm0.0139$, accuracy $=0.9060\pm0.0147$, balanced accuracy $=0.9125\pm0.0157$, and macro-F1 $=0.8942\pm0.0162$.

\begin{figure}[!htbp]
\centering
\includegraphics[width=0.77\columnwidth]{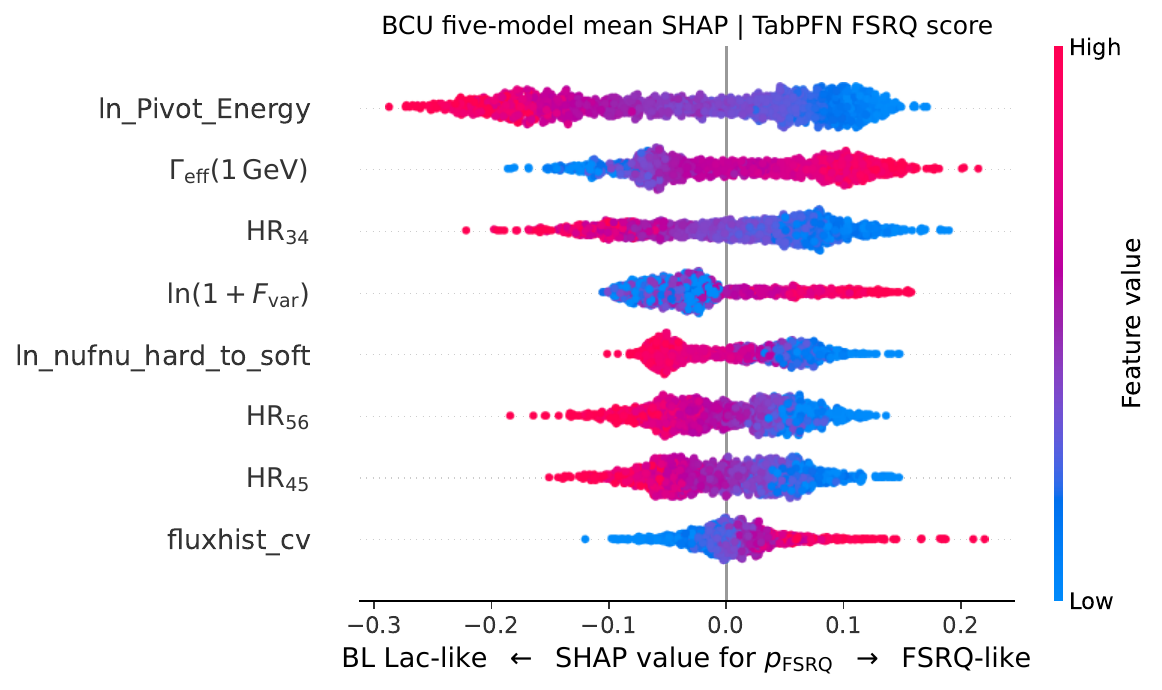}
\figcaption{SHAP summary for the BCU predictions from the final eight-feature supervised-learning branch. Each point represents a BCU; color indicates feature value, and positive (negative) SHAP values shift the prediction toward the FSRQ-like (BL Lac-like) side. For each fold-specific model, permutation SHAP is computed with 32 class-stratified sources sampled from that fold's training set as the background sample. The displayed BCU SHAP values are then obtained by applying the five final fold-specific models to the BCU set and averaging their contributions. They are therefore distinct from the full-sample labeled-source SHAP values used only for SHAP-RFE feature ranking. \revisionred{Table~\ref{tab:feature_definitions} links the feature symbols used here to the machine-readable column names.}\label{fig:shap}}
\end{figure}

For the aggregate \revisionred{OOF TabPFN FSRQ scores}, the ROC-AUC is 0.9631. Figure~\ref{fig:shap} summarizes the BCU SHAP distributions from the five final fold-specific models.

The BCU SHAP values vary most across sources for \code{ln_Pivot_Energy}, $\Gamma_{\rm eff}(1\,{\rm GeV})$, and ${\rm HR}_{34}$. Lower \code{ln_Pivot_Energy} and larger $\Gamma_{\rm eff}(1\,{\rm GeV})$, which indicates a softer spectrum near 1 GeV, generally raise the TabPFN FSRQ score. Larger ${\rm HR}_{34}$, \code{ln_nufnu_hard_to_soft}, ${\rm HR}_{56}$, and ${\rm HR}_{45}$ tend to shift the score toward the BL Lac-like side. Larger $\ln(1+F_{\rm var})$ and \code{fluxhist_cv} usually raise $\pfsrq$. These attributions show how spectral shape and variability affect the model output relative to its baseline. They do not identify the physical processes responsible for those differences.

\revisionred{For each BCU, the final TabPFN FSRQ score is the five-model mean of the fold-specific scores,}
\begin{equation}
p_{{\rm FSRQ},i}
=
\frac{1}{5}
\sum_{k=1}^{5}
p_{{\rm FSRQ},i,k},
\end{equation}
and the population standard deviation $\sigma_{p,i}$ of these five scores (\code{ddof=0}) measures dispersion across the five models and captures only that component of predictive uncertainty. We choose the operating point by maximizing Youden's $J={\rm TPR}-{\rm FPR}$ \citep{Youden1950} on the aggregate OOF ROC curve, where TPR and FPR are the \revisionred{true- and false-positive rates for FSRQs}. The resulting threshold is $\pfsrq=0.3262307$, with sensitivity 0.929 and specificity 0.896. We apply it to the \revisionred{BCU five-model means} and label scores at or above the threshold FSRQ-like. The remaining sources are BL Lac-like. Sensitivity and specificity are descriptive because we choose and assess the threshold on the same OOF predictions. The \revisionred{continuous TabPFN FSRQ score} is the primary output. Although denoted by $p_{\rm FSRQ}$, its calibration as a posterior probability of optical subclass membership in BCUs has not been established. The aggregate labeled-source OOF Brier score is 0.0647 \citep{Brier1950}, and the 10-bin expected calibration error is 0.0420 \citep{Guo2017Calibration}.

\begin{figure}[!htbp]
\centering
\includegraphics[width=0.86\columnwidth]{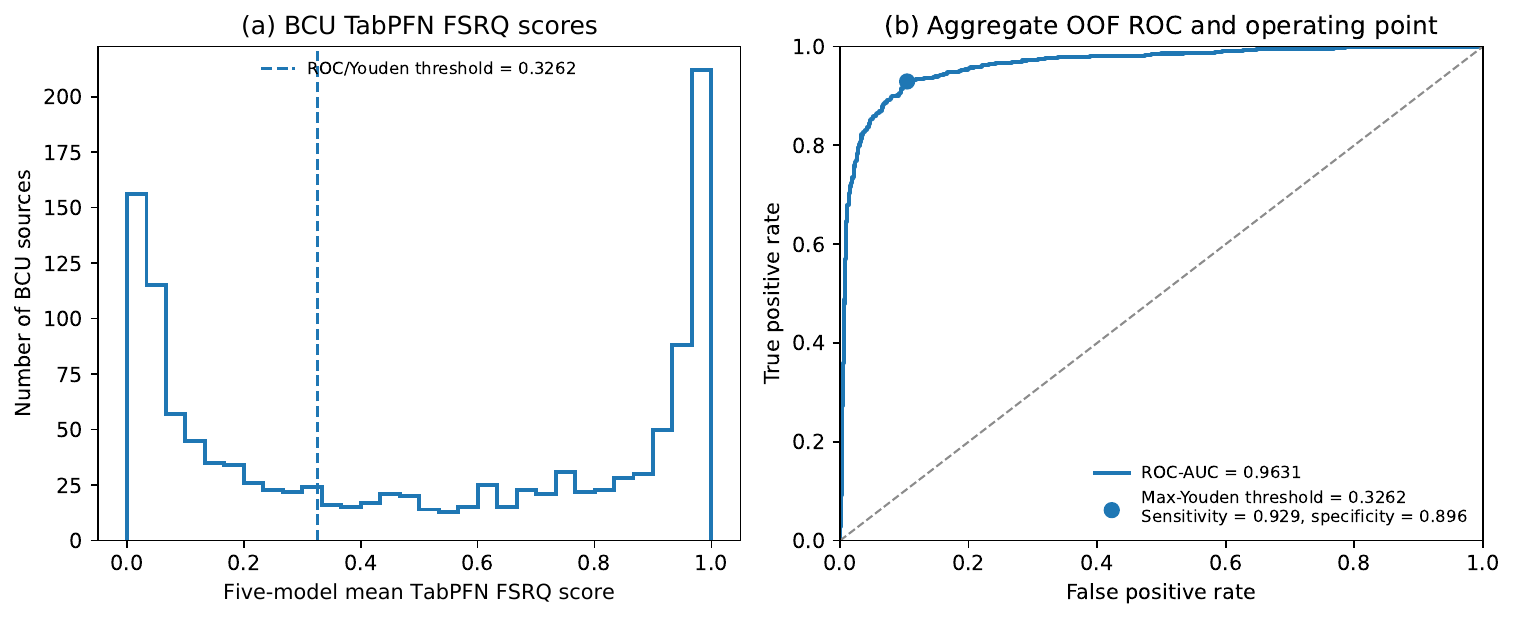}
\figcaption{\revisionred{TabPFN FSRQ scores} and the ROC-derived operating point. Left: distribution of the \revisionred{five-model mean $\pfsrq$} for 1236 BCUs; the dashed line is the maximum-Youden threshold 0.3262. Right: aggregate out-of-fold ROC curve for the final five-fold partition, with ROC-AUC 0.9631 and the selected operating point marked. The threshold defines statistical candidate labels, not optical classifications.\label{fig:bcu_prob}}
\end{figure}

Figure~\ref{fig:bcu_prob} combines the \revisionred{distribution of BCU five-model mean TabPFN FSRQ scores} with the aggregate out-of-fold ROC curve and selected operating point. Across all 1236 BCUs, the mean $\pfsrq$ is 0.5014, the median is 0.4870, and the mean fold-to-fold dispersion is 0.01905. The distribution is concentrated toward both ends: 350 sources have $\pfsrq\geq0.9$ (28.3\%), 328 have $\pfsrq\leq0.1$ (26.5\%), and 100 lie in $0.4<\pfsrq<0.6$ (8.1\%).

\revisionred{Applying this rule to the five-model mean for the 1236 BCUs gives 702 FSRQ-like and 534 BL Lac-like candidates, or 56.8\% and 43.2\%, respectively.} \revisionred{\hypersetup{citecolor=black}The candidate fractions differ from the mix in the labeled analysis sample. \citet{Ajello2022_4LACDR3} similarly found that the gamma-ray photon-index distribution of BCUs newly added in 4LAC-DR2 and DR3 required a larger relative FSRQ contribution than in their classified sample. They suggested that stronger gamma-ray flaring could make FSRQs easier to detect, while sources without secure optical subclassifications remain BCUs. Our 56.8\% FSRQ-like fraction among BCUs and 30.8\% FSRQ fraction among labeled sources are qualitatively consistent with that result. Using linear discriminant analysis, \citet{Yang2026PcaBcu} classified 468 of 807 4FGL BCUs (58.0\%) as FSRQ-like candidates.}

\revisionred{The labeled fractions, 69.2\% BL Lacs and 30.8\% FSRQs, describe the 1591 BL Lacs and 707 FSRQs among the 2298 labeled sources. The BCU fractions describe model assignments for the 1236 sources without secure optical subclassification. Neither set of fractions estimates the intrinsic subclass proportions.}

\begin{figure}[!htbp]
\centering
\includegraphics[width=0.90\columnwidth]{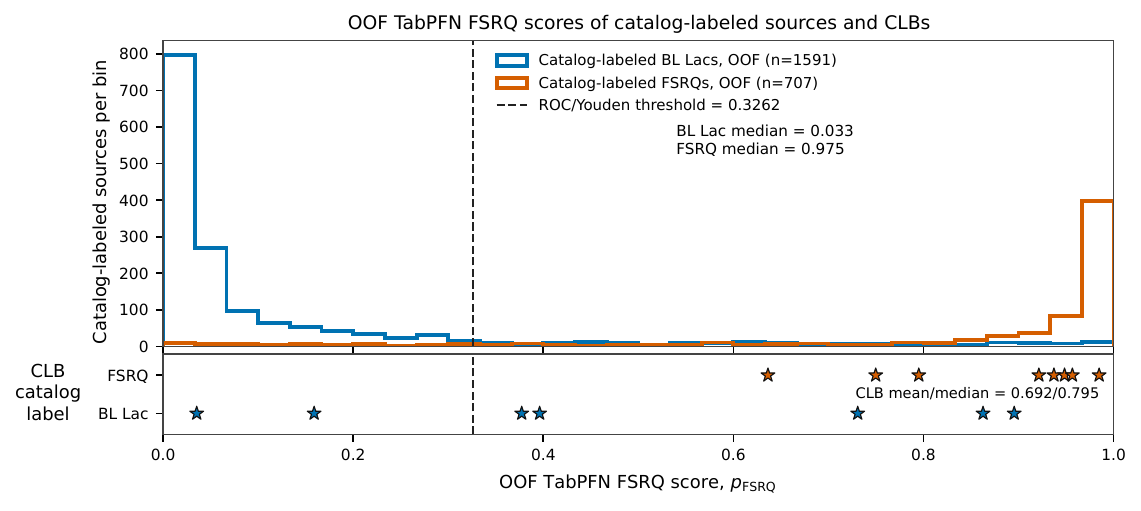}
\figcaption{\revisionred{OOF TabPFN FSRQ scores for the catalog-labeled sample and the 15 CLBs. The upper panel shows 1591 catalog-labeled BL Lacs (blue) and 707 catalog-labeled FSRQs (orange). The lower strip marks the CLBs by their scores and catalog labels (7 BL Lacs and 8 FSRQs). The dashed line marks the aggregate OOF ROC/Youden threshold, $\pfsrq=0.3262$.}\label{fig:known_clb_prob}}
\end{figure}

\revisionred{Figure~\ref{fig:known_clb_prob} shows the OOF TabPFN FSRQ scores of catalog-labeled sources and identifies the 15 CLBs within that sample. The median scores are 0.033 for all labeled BL Lacs and 0.975 for all labeled FSRQs. The CLBs have a mean of 0.692 and a median of 0.795. Because they are part of the labeled sample used for feature selection and model development, their scores are descriptive.}

\section{Unsupervised Representation Learning and Feature-space Structure}
\label{sec:unsupervised}

\subsection{PCA, UMAP, and t-SNE Representations}
\label{subsec:embeddings}

We fit three two-dimensional representations to the same 30-feature matrix. Two-component principal component analysis (PCA) is the linear reference \citep{JolliffeCadima2016PCA}. PC1 and PC2 explain 33.47\% and 19.01\% of the standardized variance (52.48\% cumulatively). Uniform manifold approximation and projection (UMAP) and t-distributed stochastic neighbor embedding (t-SNE) provide nonlinear views \citep{McInnes2018UMAP,VanderMaatenHinton2008TSNE}. The displayed coordinates, including the PC1--PC2 plane, also define the neighborhoods used below. Section~\ref{subsec:concordance} compares them with neighborhoods measured directly in the original 30-dimensional space.

\begin{figure*}[!t]
\centering
\includegraphics[width=0.98\textwidth]{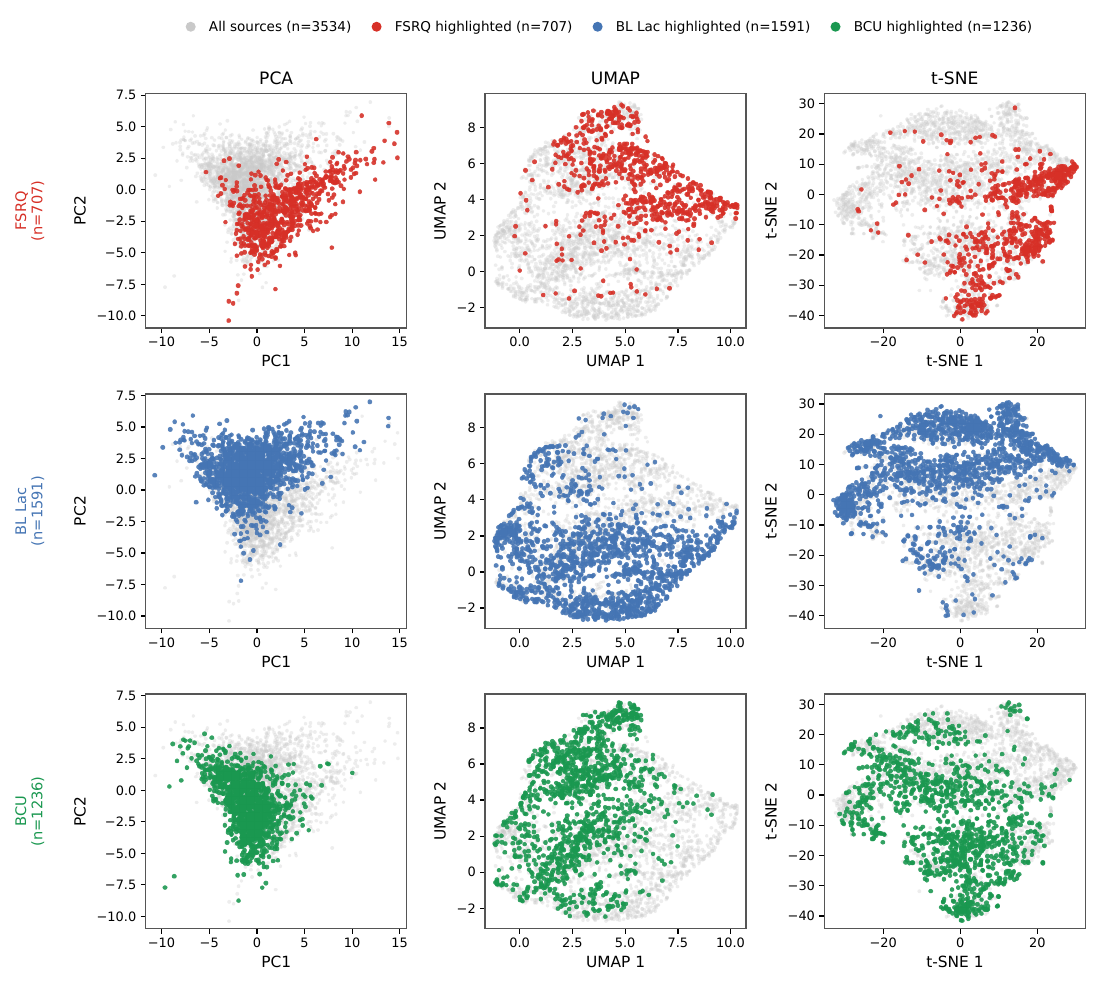}
\caption{Two-dimensional views of the 30-dimensional gamma-ray feature space obtained through unsupervised representation learning. Columns show PCA, UMAP, and t-SNE. Rows highlight FSRQs in red, BL Lacs in blue, and BCUs in green. All 3534 sources form a common gray background in every panel. The representations are constructed without class labels, TabPFN FSRQ scores, or external SED quantities; colors and labels are added only after the coordinates are fixed.\label{fig:embeddings}}
\end{figure*}

We select embedding hyperparameters by how well each map preserves neighborhoods in the standardized 30-dimensional feature space. The criterion uses distances and ranks alone. For each representation, we compute trustworthiness $T(k)$ and continuity $C(k)$ at $k=15$, 30, and 50 using the standard rank penalties \citep{VennaKaski2001Neighborhood}. For each $k$,
\begin{equation}
T(k)=1-\frac{2}{N k(2N-3k-1)}\sum_i\sum_{j\in U_i^{(k)}}(r_{ij}-k),
\end{equation}
\begin{equation}
C(k)=1-\frac{2}{N k(2N-3k-1)}\sum_i\sum_{j\in V_i^{(k)}}(\hat r_{ij}-k),
\end{equation}
where $U_i^{(k)}$ contains points among the $k$ nearest neighbors in the embedding but not in the original 30-dimensional space. The set $V_i^{(k)}$ contains the converse points, and \revisionred{$r_{ij}$ and $\hat r_{ij}$ denote distance ranks in the original feature space and the embedding, respectively}. At each $k$, we compute the harmonic mean of $T(k)$ and $C(k)$. The final neighborhood-preservation score averages these three harmonic means over $k=15$, 30, and 50. For UMAP, we search \code{n_neighbors}$=30,40,50,60,75$ and \code{min_dist}$=0.40$--$0.70$ in steps of 0.05. For t-SNE, we search perplexity $=30,50,75,100$ and early exaggeration $=8,10,12$, with random seed 42. We adopt \code{n_neighbors}$=40$ and \code{min_dist}$=0.40$ for UMAP. For t-SNE, we adopt perplexity $=100$ and early exaggeration $=8$. The corresponding selection scores are 0.9525 and 0.9625.

\revisionred{BL Lacs and FSRQs overlap in Figure~\ref{fig:embeddings}, with different relative abundances across each map. The clustering diagnostics give different descriptions of the adopted UMAP and t-SNE maps (Appendix~\ref{app:clusters}). The maximum mean silhouette coefficient favors $k=3$ for K-means, whereas the GMM--AIC fits do not favor the same three-component description (Figures~\ref{fig:cluster_diagnostics} and \ref{fig:gmm_aic}). A Gaussian component describes the projected density and need not represent a separate physical population.}

\revisionred{The three K-means regions also differ in catalog composition (Table~\ref{tab:kmeans_composition}). Among their catalog-labeled members, Group~1 is BL Lac-rich, Group~2 is FSRQ-rich, and Group~3 contains both subclasses with a BL Lac majority. BL Lacs, FSRQs, and BCUs occur in every region, with overlapping catalog subclasses across the statistical boundaries. These partitions do not establish three independent physical populations. We therefore quantify the changing subclass mixture with the local FSRQ-neighbor fraction (Section~\ref{subsec:local_fraction}). This gives a source-level population ordering within and across the regions. Its consistency across representations and with the original space is assessed in Sections~\ref{subsec:cross_rep_ordering} and \ref{subsec:concordance}. The synchrotron-peak and Compton-dominance trends along this ordering provide the physical context for interpreting it as a population sequence (Section~\ref{subsec:sed}).}

\subsection{Local FSRQ-neighbor Fraction}
\label{subsec:local_fraction}

\begin{samepage}
For each source in each representation, we define the local FSRQ-neighbor fraction
\begin{equation}
f_{{\rm F},i}^{(s)}(K)=
\frac{N_{{\rm FSRQ},i}^{(s)}(K)}{K},
\label{eq:local_fraction}
\end{equation}
where $s\in\{\mathrm{PCA},\mathrm{UMAP},\mathrm{t\mbox{-}SNE}\}$ and $N_{{\rm FSRQ},i}^{(s)}(K)$ counts FSRQs among the $K$ nearest labeled neighbors \citep{CoverHart1967NearestNeighbor}. A labeled source excludes itself; BCUs use only labeled neighbors.
\end{samepage}

We choose a common neighborhood size using the class-balanced leave-one-out Brier risk of the labeled sources \citep{Brier1950}. Over $K=5$--$200$, the representation-specific one-standard-error intervals overlap at $K=8$--$58$. The mean risk reaches its minimum at $K=38$ within that interval. The criterion uses only labeled neighbors and their catalog subclasses. Appendix~\ref{app:k} gives the full calculation.

We also define the three-space mean local FSRQ-neighbor fraction
\begin{equation}
\fbar=\frac{1}{3}\left(\fsrq^{\rm PCA}+\fsrq^{\rm UMAP}+\fsrq^{\mathrm{t\mbox{-}SNE}}\right).
\label{eq:fbar}
\end{equation}
We use population continuum to describe the gradual change in local BL Lac and FSRQ composition and the consistent ordering of sources across the representations. Local substructure can coexist with this ordering. The neighbor fraction reflects the composition of the labeled analysis sample, with its subclass abundances and selection effects. The reference $\fbar=0.5$ denotes equal BL Lac and FSRQ neighbor fractions on average across the three representations. It defines neither a calibrated subclass probability nor a physical boundary.

\begin{figure*}[!t]
\centering
\includegraphics[width=\textwidth]{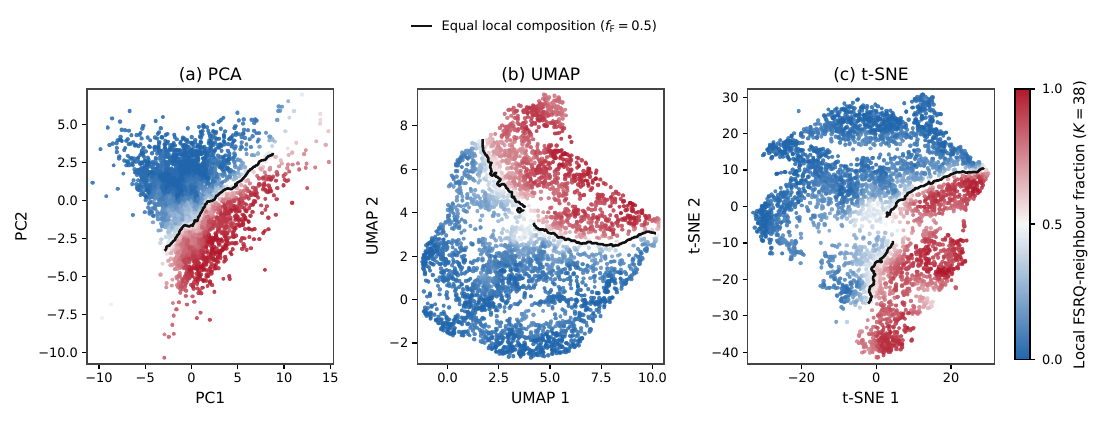}
\caption{Local FSRQ-neighbor fractions in PCA, UMAP, and t-SNE. Blue and red point colors denote BL Lac-rich ($\fsrq\rightarrow0$) and FSRQ-rich ($\fsrq\rightarrow1$) neighborhoods, consistent with \revisionred{the direction of the TabPFN FSRQ score}. \revisionred{The black curve marks the supported equal-composition locus $\fsrq=0.5$ at $K=38$.}\label{fig:local_maps}}
\end{figure*}

\revisionred{Figure~\ref{fig:local_maps} shows the FSRQ-neighbor fraction at each source and the gridded equal-composition contour. We display the contour only inside the convex hull of the labeled sources and where the distance to the $K$th labeled neighbor is below the 95th percentile of the labeled-source distances. This mask applies only to the display grid; source-level fractions use the source neighborhoods directly.}

In the maps, blue and red identify neighborhoods dominated by catalog-labeled BL Lacs and FSRQs, respectively. For a BCU, the local fraction describes the subclasses of nearby sources with similar gamma-ray features. The fraction can be compared across maps even though the maps use different coordinates.

\subsection{Cross-representation BCU Population Ordering}
\label{subsec:cross_rep_ordering}

The three local-composition measurements give consistent source-level orderings. For all 3534 sources, the pairwise Spearman rank correlations \citep{Spearman1904} \revisionred{for the PCA--UMAP, PCA--t-SNE, and UMAP--t-SNE pairs are 0.8932, 0.9037, and 0.9377, respectively.} For the 1236 BCUs alone, the corresponding correlations are 0.9016, 0.9058, and 0.9504. The agreement across representations supports a common ordering by local BL Lac/FSRQ composition.

We use the equal-weight mean $\fbar$ in Equation~(\ref{eq:fbar}) to summarize the three representations because no external criterion favors one of them. Using $\fbar=0.5$ as a descriptive reference, 503 BCUs lie on the FSRQ side ($\fbar\geq0.5$) and 733 on the BL Lac side ($\fbar<0.5$). The FSRQ side includes seven BCUs at equal composition. We use this split to summarize population locations and compare them with the supervised candidate assignments.

\section{\revisionred{Discussion}}
\label{sec:results}

\subsection{\revisionred{TabPFN FSRQ Scores} and Unsupervised-representation-based Neighborhood Ordering}
\label{subsec:concordance}

\begin{figure}[!t]
\centering
\includegraphics[width=0.79\columnwidth]{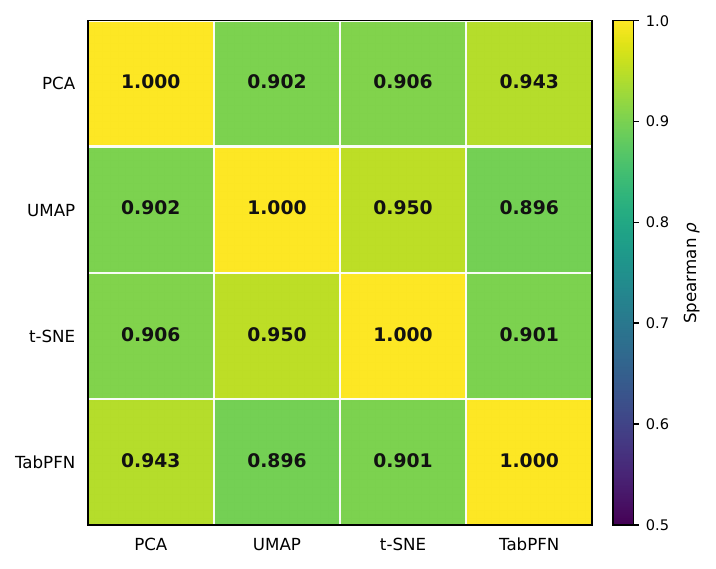}
\caption{Spearman rank-correlation matrix among the PCA, UMAP, and t-SNE local FSRQ-neighbor fractions and the \revisionred{five-model mean TabPFN FSRQ score} for the 1236 BCUs. Matrix entries give pairwise source-level Spearman coefficients. The color scale is restricted to $0.5\leq\rho\leq1.0$ to resolve differences among these uniformly strong positive correlations; bold, contrast-adaptive annotations show the coefficients rounded to three decimal places. The three-space mean local fraction correlates with $\pfsrq$ at $\rho=0.9407$.\label{fig:spearman}}
\end{figure}

The eight-feature model assigns each BCU a \revisionred{TabPFN FSRQ score $\pfsrq$.} The neighbor fraction $\fbar$ instead uses catalog subclasses only after the 30-feature coordinates are fixed. Figure~\ref{fig:spearman} compares the ranks of these two quantities. For the 1236 BCUs, the Spearman correlation between the five-model mean $\pfsrq$ and the three-space mean $\fbar$ is
\begin{equation}
\rho(\pfsrq,\fbar)=0.9407.
\end{equation}
Because all three representations use the same $K$, we rank their summed FSRQ-neighbor counts to preserve ties in $\fbar$. The coefficients for the individual representations are 0.9434 (PCA), 0.8958 (UMAP), and 0.9008 (t-SNE). For BCUs, 1000 source resamples give a 95\% bootstrap interval of 0.9334--0.9462 for the correlation with the three-space mean. Combining the labeled-source OOF TabPFN FSRQ scores with the BCU five-model means gives $\rho=0.9387$ for all 3534 sources (95\% interval 0.9343--0.9426). We stratify the full-sample resampling by analysis class and resample BCUs without stratification. The intervals describe sampling variability conditional on the fitted models and coordinates.

Among the 1034 BCUs with \code{Flags = 0}, 556 are FSRQ-like and 478 are BL Lac-like. Their score--neighborhood correlation is $\rho(\pfsrq,\fbar)=0.9416$, and the assignments and neighborhood sides agree for 83.9\% of them. The corresponding agreement for the full BCU sample is 1019/1236 (82.4\%). The two diagnostics show similar concordance in the full BCU sample and the subset with \code{Flags = 0}. \revisionred{Because they use overlapping gamma-ray features and the same catalog labels, this comparison measures internal agreement.}

To check whether the projected maps preserve the ordering, we compute the $K=38$ fraction directly in the standardized 30-dimensional feature space. It correlates with the three-space mean at $\rho=0.9658$ and with the BCU five-model mean TabPFN FSRQ score $\pfsrq$ at $\rho=0.9499$. The original-space fraction and the three-space mean fall on the same side of 0.5 for 95.6\% of BCUs. The original-space fraction and the ROC-thresholded TabPFN assignments agree for 81.4\%. Across $K=8$--$58$, the BCU $\fbar$--$\pfsrq$ correlation spans $0.9203$--$0.9413$, with directional agreement of 81.6\%--83.5\%. The original-space fraction remains correlated with $\fbar$ at $\rho=0.9120$--$0.9732$ (Appendix~\ref{app:k}). These checks show how well the projections retain the ordering within the FL16Y feature set. The CLB distributions and the 4LAC-DR3 comparison describe the locations of spectroscopic transition sources and the broadband properties along this ordering.

For the adopted UMAP and t-SNE maps, changing the number of labeled neighbors from 38 to 15, 25, or 60 gives BCU rank correlations of 0.956--0.985 with the respective $K=38$ rankings. The trends toward lower synchrotron peak frequency and higher Compton dominance also persist in the original standardized space at these neighborhood sizes.

\subsection{\revisionred{Changing-look Blazar Distributions}}
\label{subsec:clb}

\revisionred{Figure~\ref{fig:clb} marks the 15 spectroscopically documented CLBs on the three maps. Multi-epoch optical spectra establish their changing-look status. Figure~\ref{fig:known_clb_prob} provides the supervised-score distributions of catalog-labeled BL Lacs and FSRQs for reference. The CLB scores and local compositions are compared with those of the CLBCs in Figure~\ref{fig:clb_clbc_density}.}

\par\medskip\begingroup\noindent\begin{minipage}{\textwidth}
\centering
\includegraphics[width=\textwidth]{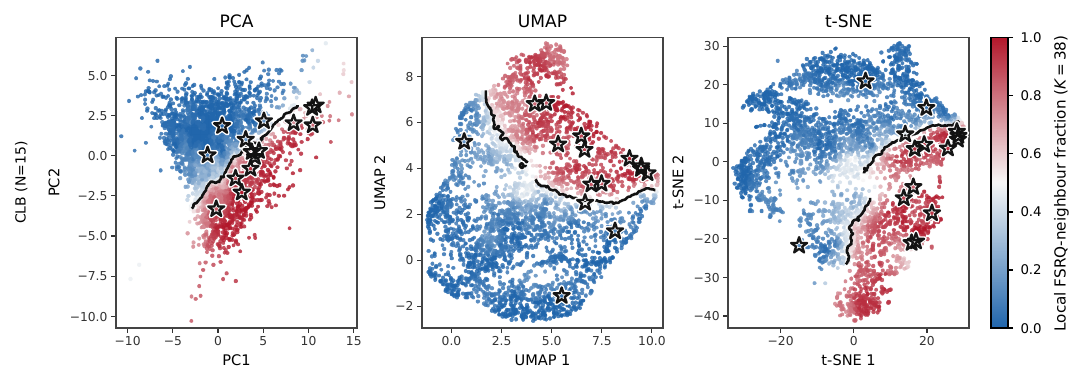}
\captionof{figure}{\revisionred{Locations of the 15 CLBs in the PCA, UMAP, and t-SNE representations. Stars mark CLBs.} \revisionred{Background points are colored by the local FSRQ-neighbor fraction at $K=38$. Black curves mark equal local composition, as in Figure~\ref{fig:local_maps}. CLB status is used only to identify the overplotted sources.}\label{fig:clb}}
\end{minipage}\par\endgroup\medskip

\subsection{\revisionred{Changing-look Blazar Candidates for Spectroscopic Follow-up}}
\label{subsec:clbc_followup}

\revisionred{Figure~\ref{fig:clbc_followup} shows the 92 CLBCs from Section~\ref{subsec:external} on the same three maps to guide spectroscopic follow-up. The candidates comprise 34 catalog-labeled BL Lacs and 58 FSRQs and are disjoint from the 15 CLBs. The map colors describe the local BL Lac/FSRQ composition around each candidate. Their scores and local compositions are compared with those of the CLBs in Figure~\ref{fig:clb_clbc_density}. Confirmation of changing-look behavior requires optical spectra from multiple epochs.}

\par\medskip\begingroup\noindent\begin{minipage}{\textwidth}
\centering
\includegraphics[width=\textwidth]{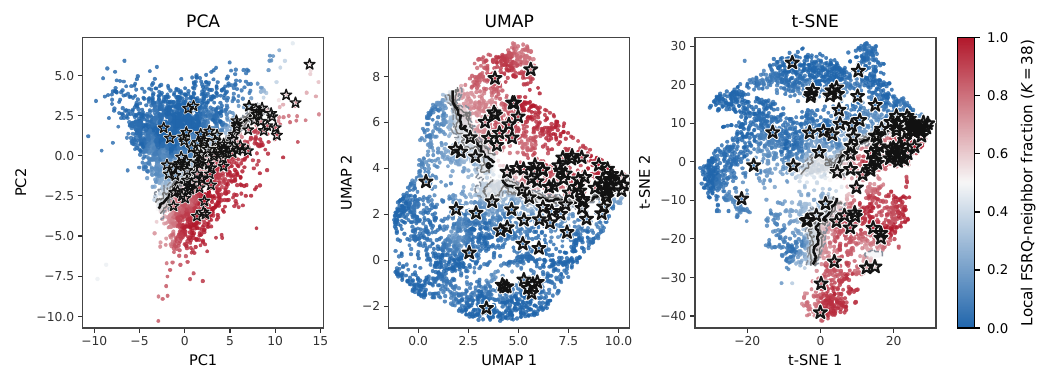}
\captionof{figure}{\revisionred{Locations of the 92 CLBCs in the PCA, UMAP, and t-SNE representations. Small black stars mark the candidates. Background points are the FL16Y analysis sources, colored by their local FSRQ-neighbor fraction at $K=38$. The map is for spectroscopic follow-up.}\label{fig:clbc_followup}}
\end{minipage}\par\endgroup\medskip

\revisionred{Figure~\ref{fig:clb_clbc_density} compares the supervised-score and three-space mean local FSRQ-neighbor-fraction distributions of the two samples. Both lists consist of catalog-labeled sources, so their TabPFN FSRQ scores are OOF estimates.}

\par\medskip\begingroup\noindent\begin{minipage}{\textwidth}
\centering
\includegraphics[width=\textwidth]{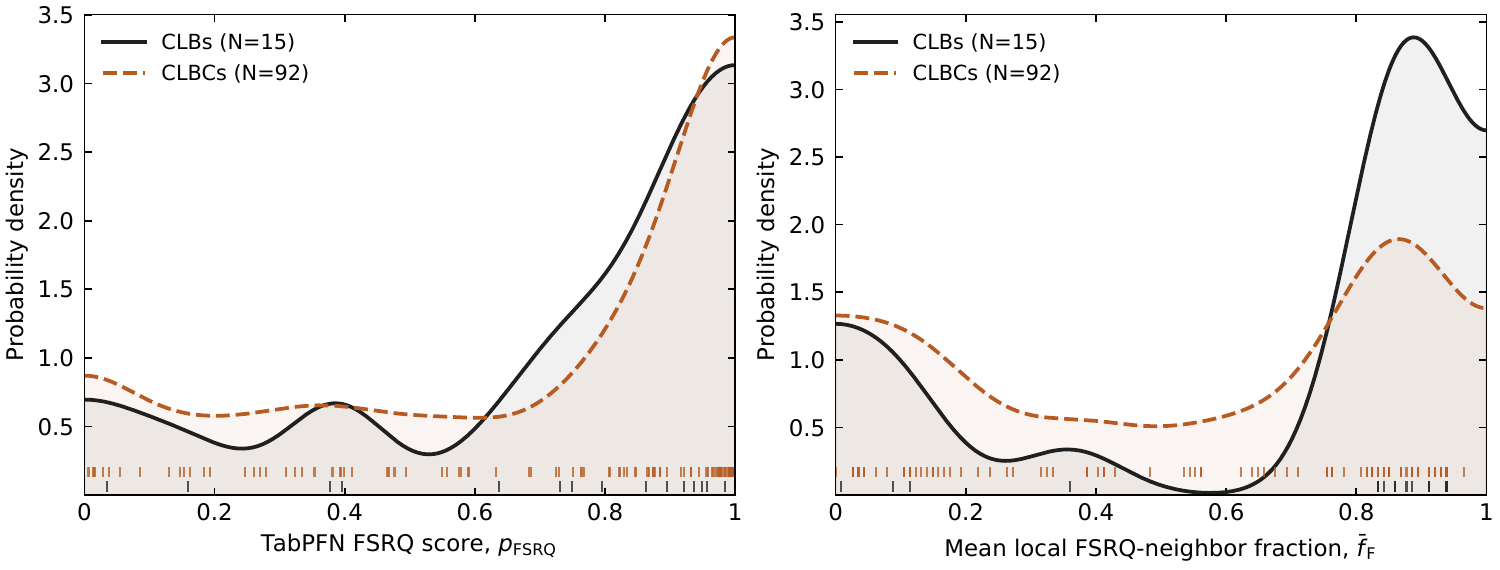}
\captionof{figure}{\revisionred{Distributions of the 15 CLBs (black solid lines) and 92 CLBCs (orange dashed lines). Left: OOF TabPFN FSRQ scores, $\pfsrq$. Right: three-space mean local FSRQ-neighbor fractions, $\fbar$. The short black ticks in the lower row and orange ticks in the upper row mark individual CLB and CLBC values, respectively. Their vertical positions are offset only for clarity and do not represent probability density. Curves are Gaussian-kernel density estimates with a common bandwidth of 0.08, reflected at 0 and 1 and normalized to unit area on $[0,1]$ for each list. Smoothing is used only to display the distributions.}\label{fig:clb_clbc_density}}
\end{minipage}\par\endgroup\medskip

\revisionred{The CLBs and CLBCs both cover broad ranges of supervised scores and local-composition fractions (Figure~\ref{fig:clb_clbc_density}). Their TabPFN FSRQ scores span 0.035--0.985 and 0.006--0.997, respectively. For the 15 CLBs, the median $\pfsrq=0.795$ indicates an FSRQ-like tendency in the gamma-ray features used by the classifier. This is qualitatively consistent with the FSRQ-like interpretation of transition blazars by \citet{Ruan2014TransitionBlazars}, based on their accretion and synchrotron-peak properties. Five sources in the present CLB sample come from that study, so this comparison is not an independent confirmation of its physical interpretation.}

\subsection{Internal Gamma-ray Trends and External SED Correspondence}
\label{subsec:sed}

We next examine how gamma-ray and broadband SED properties vary along the neighborhood ordering. Here, $\fsrq^{(s)}$ denotes the local FSRQ-neighbor fraction in representation $s\in\{{\rm PCA},{\rm UMAP},\mathrm{t\mbox{-}SNE}\}$. Increasing $\fsrq^{(s)}$ means increasing local FSRQ representation within each map. This comparison concerns differences among sources at different ranks.

\begin{figure}[!htbp]

\centering
\includegraphics[width=0.96\columnwidth]{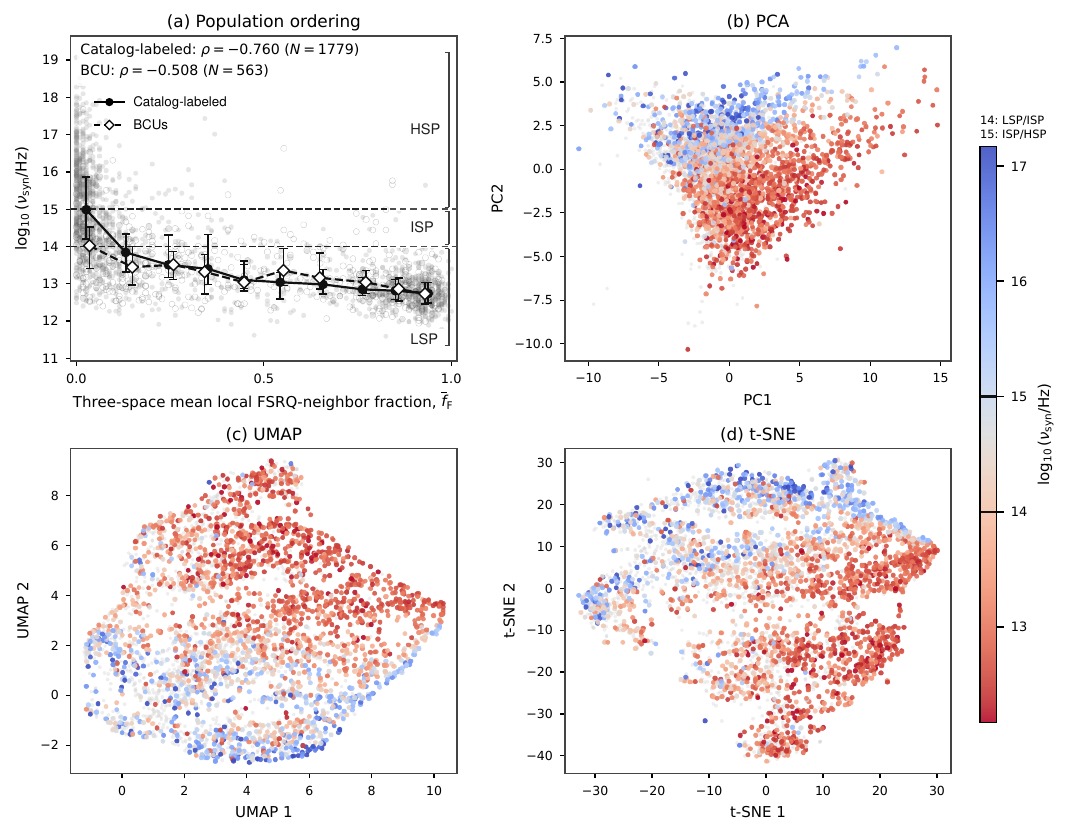}
\caption{Observer-frame synchrotron peak frequency along the population ordering and across the three final representations. Panel (a) shows source-level values and fixed-bin medians and interquartile ranges against $\fbar$ for labeled sources and BCUs. Filled circles and solid lines show the binned medians for catalog-labeled sources, while open diamonds and dashed lines show those for BCUs. Panels (b)--(d) color sources directly by $\log_{10}(\nu_{\rm syn}/{\rm Hz})$ over a common gray all-source background. Lower peak frequencies in FSRQ-rich regions are red, whereas higher peak frequencies in BL Lac-rich regions are blue. Horizontal references at 14 and 15 define the boundaries between low-, intermediate-, and high-synchrotron-peaked sources (LSP, ISP, and HSP). The dashed boundaries remain in panel (a), with HSP, ISP, and LSP marked within their respective frequency intervals; the shared color bar also marks the two boundaries. No two-dimensional interpolation or contour is drawn.\label{fig:nusyn_merged}}
\end{figure}

Along this ordering, the internal gamma-ray parameters show
$\Gamma_{\rm eff}(1\,{\rm GeV})\uparrow$, $F_{\rm var}\uparrow$,
and \revisionred{${\rm HR}_{45}\downarrow$}. Sources in FSRQ-rich neighborhoods therefore tend to have softer gamma-ray spectra, greater fractional variability, and lower mid-to-high-energy hardness. Across the three representations, the labeled-source Spearman coefficients are $0.762$--$0.835$ for $\Gamma_{\rm eff}(1\,{\rm GeV})$, $-0.753$ to $-0.704$ for ${\rm HR}_{45}$, and $0.570$--$0.581$ for $F_{\rm var}$. The monotonic transform $\ln(1+F_{\rm var})$ preserves the variability ranks. These trends characterize the ordering in its own input features. Figure~\ref{fig:nusyn_merged} compares that ordering with synchrotron peak frequencies from 4LAC-DR3.

\begin{figure}[!htbp]

\centering
\includegraphics[width=0.96\columnwidth]{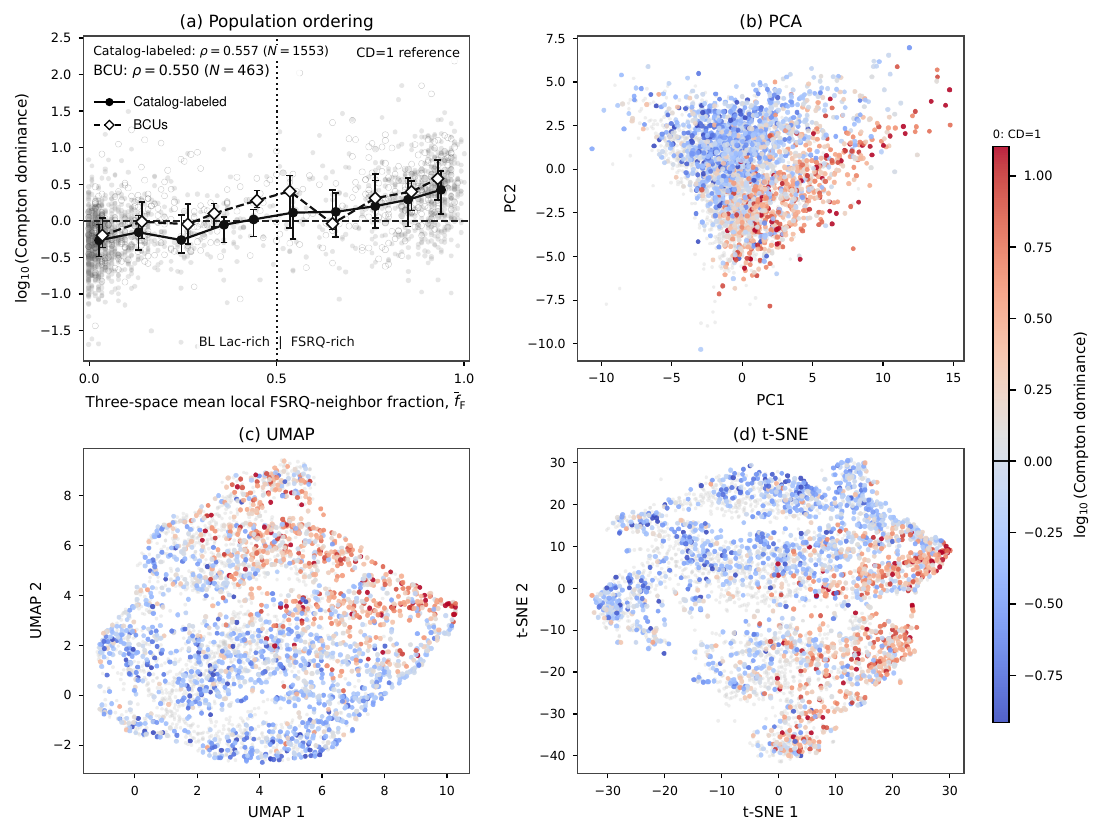}
\caption{Compton dominance along the population ordering and across the three final representations. Panel (a) shows source-level $\log_{10}{\rm CD}$ values with fixed-bin medians and interquartile ranges against $\fbar$. Filled circles and solid lines show the binned medians for catalog-labeled sources, while open diamonds and dashed lines show those for BCUs. It marks the descriptive equal-composition reference $\fbar=0.5$ and the physical reference ${\rm CD}=1$ ($\log_{10}{\rm CD}=0$). Panels (b)--(d) color sources directly by $\log_{10}{\rm CD}$ over the gray all-source background. Lower Compton dominance in BL Lac-rich regions is blue, whereas higher Compton dominance in FSRQ-rich regions is red. The ${\rm CD}=1$ division is marked on the shared color bar. No two-dimensional interpolation or contour is drawn.\label{fig:cd_merged}}
\end{figure}

Neither synchrotron peak frequency nor Compton dominance enters feature selection, model fitting, representation construction, or neighborhood-size selection. For the labeled sources, $\log_{10}(\nu_{\rm syn}/{\rm Hz})$ decreases with $\fbar$, with $\rho=-0.760$ for $N=1779$. BCUs show the same direction, with $\rho=-0.508$ for $N=563$. \revisionred{Thus, the shift to lower synchrotron peak frequencies toward FSRQ-rich neighborhoods is also present among sources whose optical subclasses remain uncertain.} Figure~\ref{fig:cd_merged} compares Compton dominance along the same ordering.

\revisionred{The high-energy SED peak also grows in strength relative to the synchrotron peak toward FSRQ-rich neighborhoods.} For $\log_{10}{\rm CD}$ versus $\fbar$, the correlation is $\rho=0.557$ for $N=1553$ labeled sources and $\rho=0.550$ for $N=463$ BCUs. Among labeled sources, part of the association reflects known SED differences between BL Lacs and FSRQs. \revisionred{The BCUs follow both SED trends when ordered by their gamma-ray neighborhoods.} The reported correlations apply to sources with available 4LAC-DR3 measurements. We do not model the effects of incomplete coverage.

The representation-specific correlations have the same signs as the three-space results. For $\log_{10}(\nu_{\rm syn}/{\rm Hz})$, they range from $-0.755$ to $-0.727$ for labeled sources and $-0.504$ to $-0.480$ for BCUs. For $\log_{10}{\rm CD}$, the ranges are 0.545--0.550 and 0.519--0.555, respectively.

\revisionred{The decrease in synchrotron peak frequency and increase in Compton dominance toward FSRQ-rich neighborhoods} are consistent with the population-level SED trends of the classical blazar sequence \citep{Fossati1998BlazarSequence,Ghisellini1998BlazarSequence,Ghisellini2017FermiSequence,PrandiniGhisellini2022}. In the classical interpretation, this SED pattern is typically associated with higher radiative power and a greater contribution from external Compton scattering. \revisionred{The CD comparison shares a gamma-ray basis with the ordering because the catalog high-energy peak is derived from LAT spectra.} Testing that interpretation would require direct constraints on quantities such as jet power, accretion-disk luminosity, broad-line-region properties, or the external radiation field. The ordering compares sources in a population and provides no temporal sequence for individual sources.

Among labeled sources, redshift increases with $\fsrq^{(s)}$, with $\rho=0.582$--0.598 across the three representations. This association can reflect the effects of spectroscopic measurability, flux limits, differences in luminosity, and cosmological evolution. It therefore does not establish a temporal direction for the ordering or independently confirm the population continuum. Of the 1236 BCUs, the 4LAC-DR3 measurements cover 563 in synchrotron peak frequency, 463 in Compton dominance, and only 100 in redshift. The catalog records this coverage source by source.

\subsection{Follow-up Applications}
\label{sec:catalog}

For 1019/1236 BCUs (82.4\%), the supervised assignment agrees with the neighborhood side. This set includes 525 BL Lac-like candidates on the BL Lac side and 494 FSRQ-like candidates on the FSRQ side. Among the 217 discordant BCUs, 208 are FSRQ-like under TabPFN and lie on the BL Lac side, and 9 show the reverse. Part of this asymmetry reflects the different decision rules. The supervised analysis uses the ROC/Youden threshold $\pfsrq=0.3262$, whereas the neighborhood comparison uses equal local composition at $\fbar=0.5$. Concordant sources can help test the candidate assignments, \revisionred{while sources with discordant diagnostics, near-threshold scores, or local compositions near 0.5 can help} identify where the diagnostics differ. Follow-up priorities also depend on catalog flags and observational feasibility. Establishing changing-look behavior requires multi-epoch spectroscopy.

\section{Conclusion}
\label{sec:summary}

The FL16Y analysis uses 3,534 high-Galactic-latitude blazars and blazar candidates, including 1,236 BCUs, to examine both candidate subclassification and the population ordering from long-term gamma-ray observations.

\begin{enumerate}
\setlength{\itemsep}{2pt}
\setlength{\parskip}{0pt}

\item \textit{Candidate classifications from gamma-ray observables.} The TabPFN classifier achieves a post-selection balanced accuracy of $0.9125\pm0.0157$ and identifies 702 FSRQ-like and 534 BL Lac-like candidates. Feature and threshold selection can make the internal performance estimate optimistic, and secure optical subclassifications require spectroscopy.

\item \textit{Agreement between the BCU diagnostics.} The five-model mean TabPFN FSRQ score and the mean local FSRQ-neighbor fraction have a Spearman correlation of $\rho=0.9407$. The source-level catalog reports both quantities. The 217 sources for which the assignments and local neighborhood sides disagree provide targets for spectroscopic follow-up.

\item \textit{Broadband properties along the neighborhood ordering.}
Synchrotron peak frequency decreases and Compton dominance increases
toward FSRQ-rich neighborhoods, including among BCUs without secure
optical subclassifications. These population-level trends are
consistent with the classical blazar-sequence framework.
\item \revisionred{\textit{Changing-look blazars and follow-up candidates.}} \revisionred{The CLB and CLBC samples span broad ranges of TabPFN FSRQ scores (0.035--0.985 and 0.006--0.997, respectively). Within the CLB sample, the median score of 0.795 indicates an FSRQ-like tendency in the gamma-ray classification features, qualitatively consistent with the interpretation of transition blazars by \citet{Ruan2014TransitionBlazars}.}

\end{enumerate}

\section*{Data Availability}

\revisionred{The BCU catalog, source-level scores and neighborhood compositions, CLB/CLBC membership list, and summary results are provided in four CSV files at China-VO PaperData (\url{https://nadc.china-vo.org/res/r101889/}). The accompanying analysis code documents the core results, figure generation, and verification. Appendix~\ref{app:catalogs} describes the data products.}

\phantomsection
\pdfbookmark[1]{Acknowledgments}{acknowledgments}
\section*{Author Contributions}
Yingzhi Ye, Ke-Rui Zhu, and Yunchuan Xiang jointly conceived this study, wrote the manuscript, and designed and tested the code. The other authors contributed to discussions at various stages of the work.

\begin{acknowledgments}
Yunchuan Xiang acknowledges support from the Doctoral Initiation Fund of China West Normal University (Grant No. 22kE040), the Open Fund of the Key Laboratory of Astroparticle Physics of Yunnan Province (Grant No. 2022Zibian3), and the National Natural Science Foundation of China (NSFC; Grant No. 12303048). Ke-Rui Zhu acknowledges support from Grant No. 12603160. Xiankai Pang acknowledges support from the National Natural Science Foundation of China (NSFC; Grant No. 12505082), the Doctoral Initiation Grant of China West Normal University (Grant No. 24KE051), and the Basic Research Grant of China West Normal University (Grant No. 25kx010). Qingquan Jiang acknowledges support from the Sichuan Provincial Science and Education Joint Key Project (Grant No. 25LHJJ0097). Yangping Luo acknowledges support from the National Natural Science Foundation of China (NSFC; Grant Nos. 12573035 and 12173028), the National Key R\&D Program of China (Grant Nos. 2021YFA1600401 and 2021YFA1600400), the Natural Science Foundation of Sichuan Province (Grant No. 2026YFTX0019), and the Chinese Space Station Telescope Project (Grant No. CMS-CSST-2021-A10). Kun Wang acknowledges support from the Yunnan Fundamental Research Projects (Grant No. 202501AT070456) and the Talent Introduction Project of the Scientific Research Foundation of Yunnan University of Finance and Economics (Grant No. 2023D49).

We thank the \textit{Fermi}-LAT Collaboration for producing and maintaining the gamma-ray catalog products used in this work and the Fermi Science Support Center for providing public access to the catalog data and documentation.
\end{acknowledgments}

\facilities{\textit{Fermi} LAT}

\software{TabPFN 8.1.0 \citep{Hollmann2025TabPFN,Grinsztajn2026TabPFN3}, SHAP 0.51.0 \citep{LundbergLee2017SHAP}, scikit-learn 1.8.0 \citep{Pedregosa2011ScikitLearn}, NumPy 2.4.4 \citep{Harris2020NumPy}, SciPy 1.17.1 \mbox{\citep{Virtanen2020SciPy}}, Matplotlib 3.10.9 \citep{Hunter2007Matplotlib}, umap-learn 0.5.12 \citep{McInnes2018UMAP}, pandas 3.0.3, PyTorch 2.12.0+cu126.}

\FloatBarrier
\restartappendixnumbering
\appendix
\phantomsection
\pdfbookmark[0]{Appendices}{appendices}

\section{Input Feature Definitions}
\label{app:features}

The supervised-learning branch starts from 30 continuous gamma-ray features and selects the final eight-feature subset by SHAP-RFE. The unsupervised representation-learning branch applies PCA, UMAP, and t-SNE to all 30 features after the preprocessing described in Section~\ref{subsec:features}. Table~\ref{tab:feature_definitions} gives the complete feature list.

\begin{table*}[!t]

\centering
\caption{Thirty continuous gamma-ray input features.\label{tab:feature_definitions}}
{\scriptsize
\renewcommand{\arraystretch}{0.92}
\begin{tabular}{r p{0.235\textwidth} p{0.385\textwidth} p{0.175\textwidth} c}
\hline\hline
No. & Feature & Main observational meaning & Underlying unit & Selected \\
\hline
1 & \code{Gamma_eff_1GeV} & \revisionred{Effective local photon index $\Gamma_{\rm eff}(1\,{\rm GeV})$} & dimensionless & Yes \\
2 & \code{LP_beta} & LogParabola curvature parameter & dimensionless & No \\
3 & \code{LP_SigCurv} & Spectral-curvature significance & dimensionless & No \\
4 & \code{ln_Pivot_Energy} & Natural logarithm of the spectral pivot energy & MeV & Yes \\
5 & \code{ln_Flux1000_DR4} & Natural logarithm of the 1--100 GeV photon flux & ${\rm ph\,cm^{-2}\,s^{-1}}$ & No \\
6 & \code{ln_Energy_Flux100_DR4} & Natural logarithm of the 100 MeV--100 GeV energy flux & ${\rm erg\,cm^{-2}\,s^{-1}}$ & No \\
7 & \code{ln_Signif_Avg_DR4} & Natural logarithm of mean detection significance & dimensionless & No \\
8 & \code{ln_Npred} & Natural logarithm of predicted photon counts & counts & No \\
9 & \code{ln_Variability_Index} & Natural logarithm of the long-term variability index & dimensionless & No \\
10 & \code{FracVar_log1p} & $\ln(1+F_{\rm var})$ for long-term fractional variability & dimensionless & Yes \\
11 & \code{nuFnu_Band_1} & 50--100 MeV band energy flux & ${\rm erg\,cm^{-2}\,s^{-1}}$ & No \\
12 & \code{nuFnu_Band_2} & 100--300 MeV band energy flux & ${\rm erg\,cm^{-2}\,s^{-1}}$ & No \\
13 & \code{nuFnu_Band_3} & 0.3--1 GeV band energy flux & ${\rm erg\,cm^{-2}\,s^{-1}}$ & No \\
14 & \code{nuFnu_Band_4} & 1--3 GeV band energy flux & ${\rm erg\,cm^{-2}\,s^{-1}}$ & No \\
15 & \code{nuFnu_Band_5} & 3--10 GeV band energy flux & ${\rm erg\,cm^{-2}\,s^{-1}}$ & No \\
16 & \code{nuFnu_Band_6} & 10--30 GeV band energy flux & ${\rm erg\,cm^{-2}\,s^{-1}}$ & No \\
17 & \code{nuFnu_Band_7} & 30--100 GeV band energy flux & ${\rm erg\,cm^{-2}\,s^{-1}}$ & No \\
18 & \code{nuFnu_Band_8} & 100 GeV--1 TeV band energy flux & ${\rm erg\,cm^{-2}\,s^{-1}}$ & No \\
19 & \code{hr12} & Adjacent-band hardness ratio between bands 1 and 2 & dimensionless & No \\
20 & \code{hr23} & Adjacent-band hardness ratio between bands 2 and 3 & dimensionless & No \\
21 & \code{hr34} & \revisionred{Adjacent-band hardness ratio ${\rm HR}_{34}$} & dimensionless & Yes \\
22 & \code{hr45} & \revisionred{Adjacent-band hardness ratio ${\rm HR}_{45}$} & dimensionless & Yes \\
23 & \code{hr56} & \revisionred{Adjacent-band hardness ratio ${\rm HR}_{56}$} & dimensionless & Yes \\
24 & \code{hr67} & Adjacent-band hardness ratio between bands 6 and 7 & dimensionless & No \\
25 & \code{hr78} & Adjacent-band hardness ratio between bands 7 and 8 & dimensionless & No \\
26 & \code{ln_nufnu_mid} & Natural logarithm of the summed 1--30 GeV energy flux & ${\rm erg\,cm^{-2}\,s^{-1}}$ & No \\
27 & \code{ln_nufnu_hard_to_soft} & Natural logarithm of the hard-to-soft energy-flux ratio & dimensionless & Yes \\
28 & \code{fluxhist_cv} & Coefficient of variation of the valid 16-bin flux history & dimensionless & Yes \\
29 & \code{fluxhist_peak_to_mean} & Peak-to-mean ratio of the valid 16-bin flux history & dimensionless & No \\
30 & \code{sqrtts_hist_mean} & Mean detection significance over the valid 16-bin history & dimensionless & No \\
\hline
\end{tabular}
}

\begin{minipage}{0.93\textwidth}
\scriptsize
\raggedright
\textit{Note.} ``Selected'' marks the features retained by the SHAP-RFE supervised-learning branch. The unsupervised representation-learning coordinate construction uses all 30 features after the preprocessing in Section~\ref{subsec:features}. Catalog labels enter only in the subsequent label-informed post hoc neighborhood analysis. For logarithmic features, the listed unit is that of the underlying catalog quantity before the logarithm is taken. 
\end{minipage}
\end{table*}

The principal derived quantities are evaluated as follows. For PowerLaw sources, \revisionred{$\Gamma_{\rm eff}(1\,{\rm GeV})$} is set equal to the catalog photon index $\Gamma$. For LogParabola sources,
\begin{equation}
\Gamma_{\rm eff}(E)=\alpha+2\beta\ln\left(\frac{E}{E_{\rm piv}}\right),
\end{equation}
evaluated at $E=1\,{\rm GeV}$. Feature names beginning with \code{ln} use natural logarithms. \code{ln_Flux1000_DR4} is the natural logarithm of the 1--100 GeV photon flux after division by its native unit. Likewise, \code{ln_Energy_Flux100_DR4} is the natural logarithm of the 100 MeV--100 GeV energy flux after division by its native unit.

Following \citet{SazParkinson2016ML} and the use of hardness-ratio features by \citet{Zhu2026Redshift}, we calculate adjacent-band hardness ratios from the $\nu F_\nu$ energy flux $F_i$ in SED band $i$ as
\begin{equation}
\revisionred{{\rm HR}_{i,i+1}}=\frac{F_{i+1}-F_i}{F_{i+1}+F_i},\qquad i=1,\ldots,7.
\end{equation}
The mid-energy and hard-to-soft summaries are
\begin{align}
x_{\rm mid} &= \ln\left[\frac{F_4+F_5+F_6}{1\,{\rm erg\,cm^{-2}\,s^{-1}}}\right],\\
x_{\rm h/s} &= \ln\left(\frac{F_7+F_8}{F_1+F_2+F_3}\right).
\end{align}
For valid 16-bin histories, \code{fluxhist_cv} is the population standard deviation of the 16 annual fluxes divided by their mean. \code{fluxhist_peak_to_mean} is the maximum divided by the mean flux, and \code{sqrtts_hist_mean} is the mean of the valid square-root test-statistic ($\sqrt{\rm TS}$) values. Logarithms are evaluated only for positive arguments and ratios only for nonzero denominators. Otherwise, values are retained as missing and handled by the branch-specific preprocessing in Section~\ref{subsec:features}.

\FloatBarrier

\section{Neighborhood-size Diagnostic}
\label{app:k}

The common neighborhood size is selected from labeled sources only. For representation $s$, let $\widehat p_i^{(s)}(K)$ be the leave-one-out local FSRQ fraction and $y_i=0$ for a BL Lac or 1 for an FSRQ. With $\ell_i^{(s)}(K)=[\widehat p_i^{(s)}(K)-y_i]^2$, the class-balanced Brier-type risk is
\begin{equation}
R_s(K)=\frac{1}{2}\left[
\frac{1}{N_{\rm BLL}}\sum_{i\in{\rm BLL}}\ell_i^{(s)}(K)+
\frac{1}{N_{\rm FSRQ}}\sum_{i\in{\rm FSRQ}}\ell_i^{(s)}(K)
\right].
\end{equation}
The analytic standard error is $\mathrm{SE}_s(K)=\{[v_{\rm BLL}(K)/N_{\rm BLL}+v_{\rm FSRQ}(K)/N_{\rm FSRQ}]/4\}^{1/2}$, where $v_c(K)$ is the sample variance of source-level losses in class $c$. Shared neighbors make the standard error a heuristic selection scale. No random resampling is used. For each representation, the acceptable set is the contiguous component containing the minimum-risk value $K_s^*$ for which $R_s(K)\leq R_s(K_s^*)+\mathrm{SE}_s(K_s^*)$. The acceptable sets intersect over $K=8$--$58$, within which the three-space mean risk is minimized at $K=38$ (Figure~\ref{fig:kselect}). Selection uses only labeled-source neighborhoods and catalog labels.

For each integer $K=8$--$58$ (Figure~\ref{fig:ksensitivity}), the original-space and three-space-mean local fractions have $\rho=0.9120$--$0.9732$ and agree relative to 0.5 for 92.4\%--96.1\% of BCUs.
\par\medskip
\noindent\begin{minipage}{\textwidth}

\centering
\includegraphics[width=0.88\textwidth]{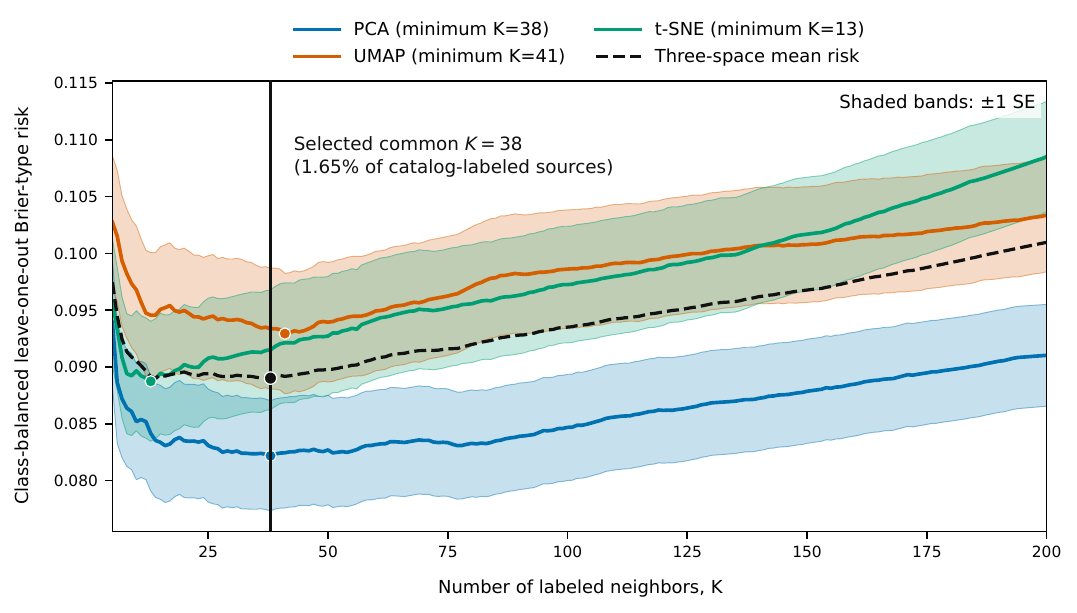}
\captionof{figure}{Class-balanced leave-one-out Brier risk as a function of neighborhood size. The selected common value is $K=38$, the minimum of the three-space mean risk within the common one-standard-error interval. The criterion uses only labeled-source neighborhoods and catalog labels.\label{fig:kselect}}
\end{minipage}\par\smallskip

\noindent\begin{minipage}{\textwidth}

\centering
\includegraphics[width=0.98\textwidth]{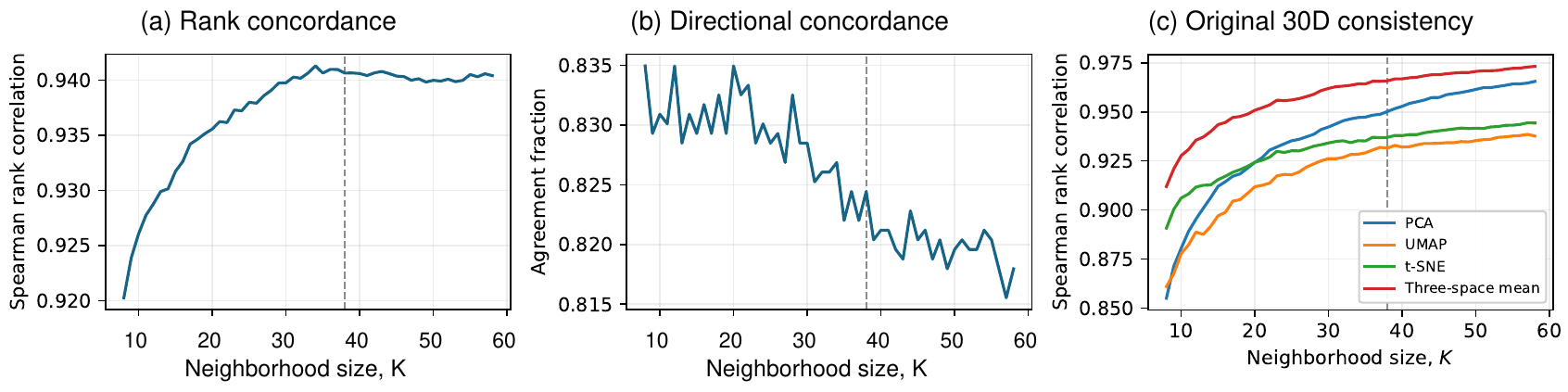}
\captionof{figure}{Sensitivity to neighborhood size over $K=8$--$58$. (a) BCU rank concordance between the three-space mean local fraction and the TabPFN FSRQ score. (b) Directional agreement. \revisionred{(c)} Rank concordance between the original standardized 30-dimensional fraction and the two-dimensional results. The dashed vertical line marks $K=38$.\label{fig:ksensitivity}}

\end{minipage}
\par\medskip

\subsection{\revisionred{Clustering Diagnostics and Local Composition}}
\label{app:clusters}

\revisionred{We apply K-means to the fixed two-dimensional UMAP and t-SNE coordinates of all 3534 sources, without using catalog classes in the fits. Each fit uses ten initializations, random seed 42, at most 1000 iterations, and a tolerance of $10^{-4}$. We evaluate the mean silhouette coefficient for $k=2$--$20$ \citep{Rousseeuw1987Silhouette}. It peaks at $k=3$ in both maps, with values of 0.425 for UMAP and 0.445 for t-SNE. Figure~\ref{fig:cluster_diagnostics} shows these curves and the catalog-class composition of the corresponding three-region partitions.}

\par\medskip\noindent\begin{minipage}{\textwidth}
\centering
\includegraphics[width=0.94\textwidth]{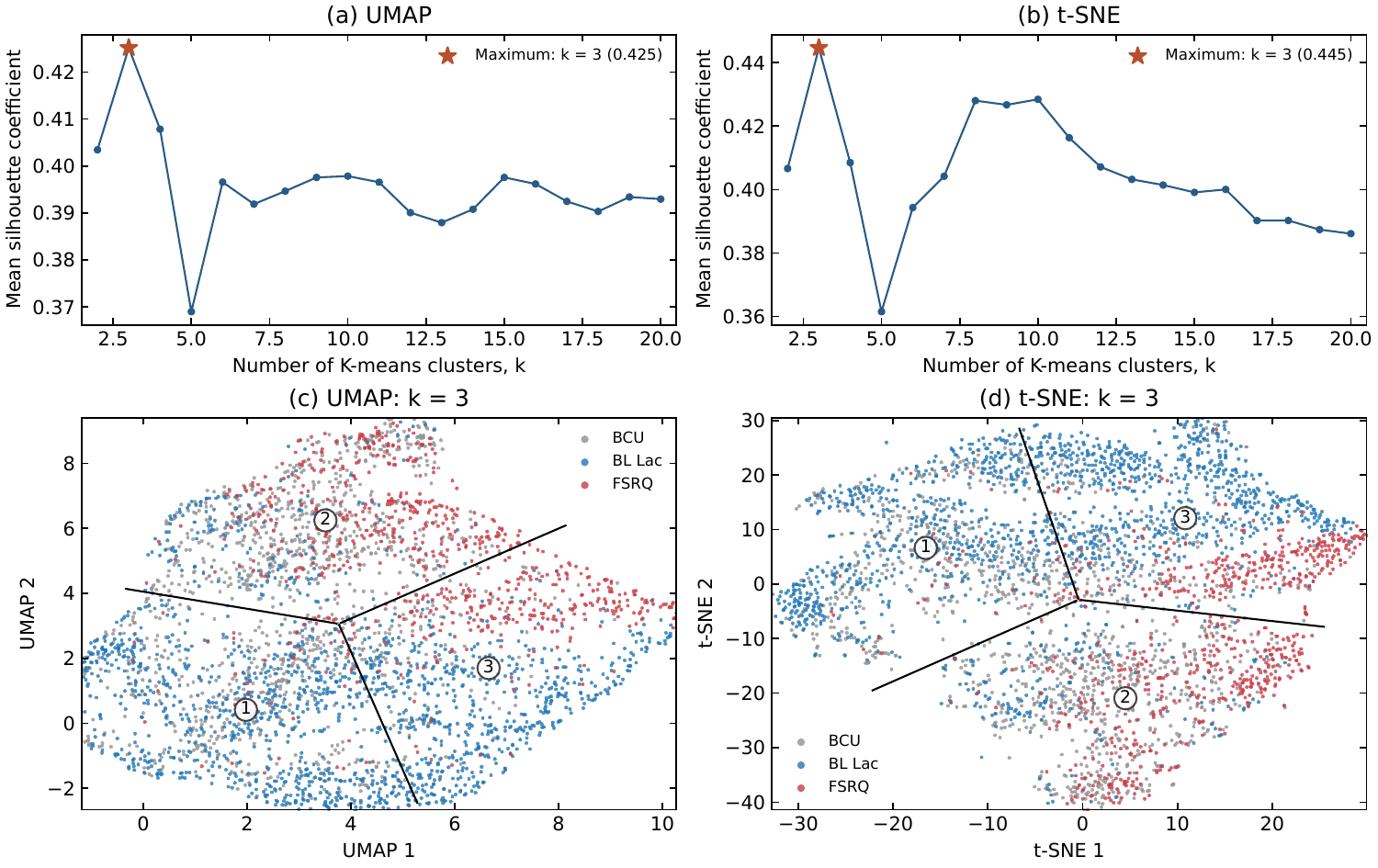}
\captionof{figure}{\revisionred{K-means diagnostics in the fixed UMAP (left) and t-SNE (right) maps. (a,b) Mean silhouette coefficient for $k=2$--$20$; stars mark the maxima at $k=3$. (c,d) The corresponding three-region partitions, colored by catalog class: BL Lacs (blue), FSRQs (red), and BCUs (gray). Black lines show the K-means decision boundaries within the data hull, and circled numbers identify the regions in Table~\ref{tab:kmeans_composition}. Catalog classes enter only the post-hoc coloring and composition counts.}\label{fig:cluster_diagnostics}}
\end{minipage}\par\medskip

\par\medskip\noindent\begin{minipage}{\textwidth}
\centering
\captionof{table}{\revisionred{Catalog-class composition of the $k=3$ K-means partitions.}\label{tab:kmeans_composition}}
{\small\renewcommand{\arraystretch}{1.22}
\begin{tabular*}{\textwidth}{@{\extracolsep{\fill}}llrrrrr@{}}
\toprule
\revisionred{Map} & \revisionred{Group} & \revisionred{$N$} & \revisionred{BL Lac} & \revisionred{FSRQ} & \revisionred{BCU} & \revisionred{FSRQ/labeled} \\
\midrule
\revisionred{UMAP} & \revisionred{1} & \revisionred{1314} & \revisionred{813} & \revisionred{42} & \revisionred{459} & \revisionred{4.9\%} \\
\revisionred{UMAP} & \revisionred{2} & \revisionred{1195} & \revisionred{171} & \revisionred{382} & \revisionred{642} & \revisionred{69.1\%} \\
\revisionred{UMAP} & \revisionred{3} & \revisionred{1025} & \revisionred{607} & \revisionred{283} & \revisionred{135} & \revisionred{31.8\%} \\
\revisionred{t-SNE} & \revisionred{1} & \revisionred{1127} & \revisionred{663} & \revisionred{36} & \revisionred{428} & \revisionred{5.2\%} \\
\revisionred{t-SNE} & \revisionred{2} & \revisionred{1171} & \revisionred{173} & \revisionred{380} & \revisionred{618} & \revisionred{68.7\%} \\
\revisionred{t-SNE} & \revisionred{3} & \revisionred{1236} & \revisionred{755} & \revisionred{291} & \revisionred{190} & \revisionred{27.8\%} \\
\bottomrule
\end{tabular*}}
\par\smallskip
{\footnotesize\raggedright\textit{Note.} \revisionred{The last column is the FSRQ fraction among catalog-labeled BL Lacs and FSRQs in that group; BCUs are excluded from this denominator. Group numbers increase with the mean horizontal coordinate in each map and do not define physical classes.}\par}
\end{minipage}\par\medskip

\revisionred{Table~\ref{tab:kmeans_composition} gives the catalog composition of each K-means partition. The FSRQ fractions among labeled members of Groups~1, 2, and 3 are 4.9\%, 69.1\%, and 31.8\% in UMAP, and 5.2\%, 68.7\%, and 27.8\% in t-SNE. Group~1 is strongly BL Lac-rich, Group~2 has an FSRQ majority among labeled sources, and Group~3 contains both subclasses with a BL Lac majority. BCUs occur in all three regions. Thus, the partitions recover differences in the mixture of known subclasses. The catalog subclasses remain mixed across the statistical boundaries, which do not define clear physical-class boundaries. These composition measurements do not identify a separate physical class for each region.}

\revisionred{We fit GMMs to all 3534 sources in each adopted two-dimensional UMAP and t-SNE map, without refitting the representations or using class labels. We vary only the number of Gaussian components, $k=1$--$60$. Each model uses full covariance matrices, ten K-means initializations, random seed 42, a maximum of 1000 iterations, a convergence tolerance of $10^{-4}$, and covariance regularization of $10^{-6}$. All 120 fits converge. We compare models within each representation using $\mathrm{AIC}=2q-2\ln\widehat{L}$, where $q=6k-1$ is the number of free parameters and $\widehat{L}$ is the fitted likelihood \citep{Akaike1974}.}

\revisionred{Figure~\ref{fig:gmm_aic} shows that the GMM--AIC fits do not recover the three-component description favored by the K-means diagnostics. Increasing the Gaussian component count improves the density fit over much of the tested range before the curves flatten. The numerical minima occur at component counts well above three; thus, GMM--AIC does not support the same three-region description. The two approaches do not provide a common small number of groups. Their objectives differ: K-means minimizes within-cluster squared distances, while GMM components approximate the projected density. This disagreement concerns statistical descriptions of the maps and does not by itself establish a continuous physical population.}

\revisionred{The three-region composition analysis identifies BL Lac-rich and FSRQ-rich regions together with regions containing both subclasses, without assigning a distinct physical class to every partition. These diagnostics provide insufficient support for treating the three regions as independent physical populations. We therefore describe the population through local FSRQ-neighbor fractions, which retain composition differences within and across those boundaries. Section~\ref{subsec:sed} then examines how synchrotron peak frequency and Compton dominance vary along this ordering. Their consistent trends across the representations support the population-sequence interpretation.}

\par\medskip\noindent\begin{minipage}{\textwidth}
\centering
\includegraphics[width=0.9\textwidth]{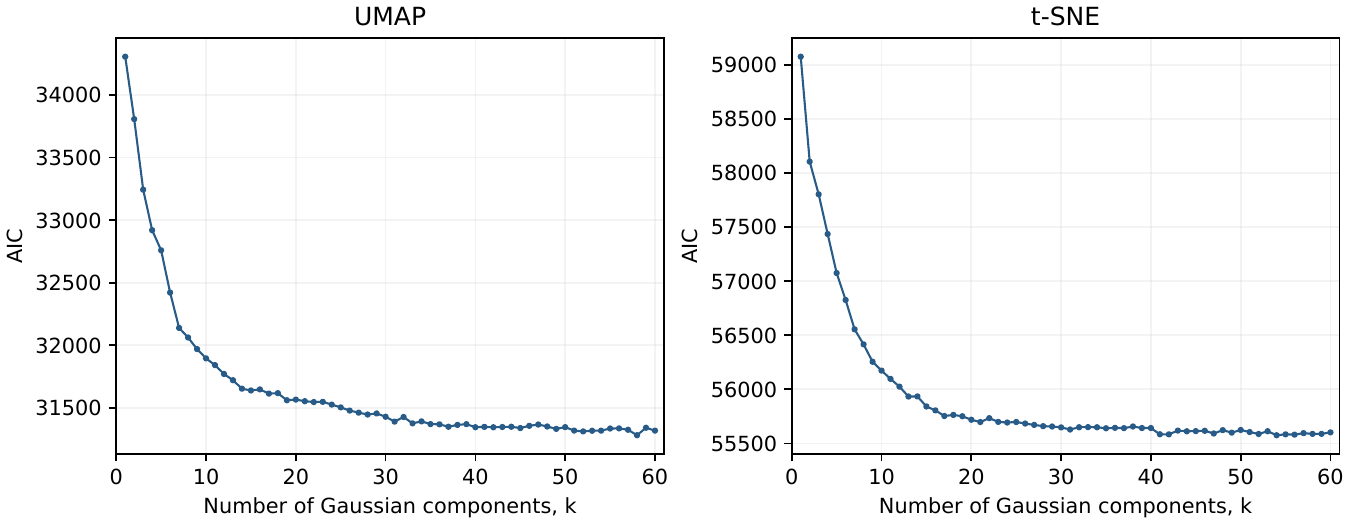}
\captionof{figure}{\revisionred{AIC versus the number of Gaussian mixture components in the adopted UMAP and t-SNE maps. All other mixture-model settings and the input coordinates are held fixed. AIC values are compared within each representation. The component count $k$ is distinct from the neighborhood size $K$ in Figures~\ref{fig:kselect} and \ref{fig:ksensitivity}.}\label{fig:gmm_aic}}
\end{minipage}\par\medskip

\setcounter{dbltopnumber}{4}
\renewcommand{\dbltopfraction}{0.99}
\renewcommand{\dblfloatpagefraction}{0.82}
\setlength{\dbltextfloatsep}{6pt plus 2pt minus 2pt}
\setlength{\dblfloatsep}{5pt plus 2pt minus 2pt}

\FloatBarrier
\section{Machine-readable Catalogs and Statistical Products}
\label{app:catalogs}

\revisionred{Table~\ref{tab:catalog_products} lists the four released CSV files and their record counts, column counts, and uses. Section~\ref{subsec:external} describes the external data and literature samples.}

\par\medskip\noindent\begin{minipage}{\textwidth}

\centering
\captionof{table}{\revisionred{Released machine-readable data products.}\label{tab:catalog_products}}
{\footnotesize
\setlength{\tabcolsep}{3pt}
\renewcommand{\arraystretch}{1.02}
\begin{tabular}{@{}p{0.40\textwidth}rrp{0.39\textwidth}@{}}
\toprule
\revisionred{CSV file} & Rows & Columns & Principal use \\
\midrule
\revisionred{\path{bcu_master_catalog.csv}} & \revisionred{1236} & \revisionred{39} & \revisionred{BCU predictions and follow-up diagnostics} \\
\revisionred{\path{all_source_scores_and_neighborhoods.csv}} & \revisionred{3534} & \revisionred{26} & \revisionred{All-source scores, neighborhoods, and SED quantities} \\
\revisionred{\path{clb_clbc_membership.csv}} & \revisionred{107} & \revisionred{15} & \revisionred{CLB/CLBC membership and literature provenance} \\
\revisionred{\path{main_scientific_results.csv}} & \revisionred{34} & \revisionred{14} & \revisionred{Numerical summaries of the reported results} \\
\bottomrule
\end{tabular}
\par\smallskip
\raggedright\textit{Note.} \revisionred{Row counts refer to records in each file; the files overlap in source membership. The original-space neighborhood fraction and the synchrotron-peak and Compton-dominance quantities are columns of the all-source file, not separate released tables.}
\par}
\end{minipage}\par\medskip

\revisionred{The BCU catalog includes the five fold-specific scores, their mean and dispersion, candidate classes, coordinates, neighbor counts and fractions, external matching and SED fields, and concordance diagnostics. CLB/CLBC membership and supporting references are stored in the separate membership file (15 CLBs and 92 CLBCs). The all-source file includes the original 30-dimensional neighbor fraction and the available synchrotron-peak and Compton-dominance values. Redshift and matching fields for BCUs are in the BCU catalog.}

\FloatBarrier
\bibliographystyle{aasjournalv7.1}
\bibliography{references_aas}

\end{document}